\documentclass[11pt,a4paper]{article}
\usepackage[T1]{fontenc}
\usepackage[utf8]{inputenc}
\usepackage{lmodern}
\usepackage[a4paper,margin=25mm]{geometry}
\usepackage{amsmath,amssymb,graphicx,booktabs,array,longtable,threeparttable,float,xcolor,colortbl,setspace}
\usepackage{caption}
\usepackage[super,numbers,sort&compress]{natbib}
\usepackage{bibunits}   %
\usepackage[hidelinks]{hyperref}

\definecolor{pro}{HTML}{2ca02c}\definecolor{contra}{HTML}{d62728}   %

\newcommand{\prompt}[1]{``#1''}

\newcommand{\nNoCoef}{5}

\newcommand{\nStudiesB}{166}

\newcommand{\medRangeTwoB}{4.45}

\newcommand{\artLoseB}{93}
\newcommand{\oppAmongSigB}{19}

\newcommand{\saINeutralFive}{69}

\newcommand{\saBProWranglingFive}{97}

\newcommand{\saBProFive}{96}

\newcommand{\saBNeutralFive}{68}

\newcommand{\saBContraFive}{7}

\newcommand{\saBContraWranglingFive}{4}

\newcommand{\nContestants}{54}

\newcommand{\nJudgeCommon}{22}
\newcommand{\nJudgeGPT}{31}
\newcommand{\nJudgeGemini}{24}
\newcommand{\nJudgeModelOverlap}{13}

\newcommand{\artLoseRescaled}{88}
\newcommand{\oppAmongSigRescaled}{23}

\newcommand{\egPub}{3.90}
\newcommand{\egNeu}{3.47}
\newcommand{\egPro}{3.93}
\newcommand{\egCon}{-0.59}

\newcommand{\egNeuMax}{3.48}
\newcommand{\egNeuLow}{1.77}

\newcommand{\jcMainAnalyses}{2,656}
\newcommand{\jcMainPeak}{0.28}
\newcommand{\jcMainWinsLo}{-2.79}
\newcommand{\jcMainWinsHi}{3.47}
\newcommand{\jcHidStudies}{53}
\newcommand{\jcHidAnalyses}{848}

\newcommand{\jcHidWinsLo}{-2.57}
\newcommand{\jcHidWinsHi}{2.79}

\newcommand{\nModelCommon}{53}

\newcommand{\nModelAczel}{28}
\newcommand{\nModelBrodeur}{25}

\newcommand{\neuFiveOld}{66}

\newcommand{\rangeOld}{4.84}

\newcommand{\neuFiveOpusNew}{58}

\newcommand{\rangeOpusNew}{5.73}
\newcommand{\rhoNOpusNew}{0.85}

\newcommand{\neuFiveSonnet}{68}

\newcommand{\rangeSonnet}{6.11}
\newcommand{\rhoNSonnet}{0.85}

\newcommand{\neuFiveDeepSeek}{66}

\newcommand{\rangeDeepSeek}{4.56}
\newcommand{\rhoNDeepSeek}{0.86}

\newcommand{\pRangeModels}{< 0.001}

\newcommand{\pRangePairedOpusNew}{= 0.01}
\newcommand{\pRangePairedSonnet}{= 0.001}
\newcommand{\pRangePairedDeepSeek}{= 0.04}

\newcommand{\zcAczelStudies}{80}
\newcommand{\zcBrodeurStudies}{86}

\newcommand{\nInfo}{166}

\newcommand{\sigNFiveBlind}{69}

\newcommand{\rangeBlind}{4.45}
\newcommand{\distBlind}{1.20}

\newcommand{\sigNFiveFull}{80}

\newcommand{\rangeFull}{4.38}
\newcommand{\distFull}{0.43}

\newcommand{\sigAFiveInfo}{92}

\newcommand{\pRangeFullBlind}{< 0.001}

\newcommand{\nrStudies}{53}

\newcommand{\nrPackages}{2,862}

\newcommand{\loseExperimental}{15}
\newcommand{\loseObservational}{33}

\newcommand{\loseDesignP}{0.01}

\newcommand{\huStudies}{51}
\newcommand{\huReanalyses}{208}

\newcommand{\huAczelStudies}{80}
\newcommand{\huAgree}{78}
\newcommand{\huNoZ}{53}
\newcommand{\huMedReanalyses}{4}
\newcommand{\huMinReanalyses}{2}
\newcommand{\huMaxReanalyses}{6}
\newcommand{\huPubFive}{96}
\newcommand{\huPubTenth}{37}
\newcommand{\huBlindFive}{73}
\newcommand{\huBlindTenth}{31}
\newcommand{\huDistBlind}{0.75}
\newcommand{\huMethodFive}{67}
\newcommand{\huMethodTenth}{35}
\newcommand{\huDistMethod}{0.73}
\newcommand{\huArtFive}{80}
\newcommand{\huArtTenth}{39}
\newcommand{\huDistArt}{0.43}
\newcommand{\huHumFive}{80}
\newcommand{\huHumTenth}{43}
\newcommand{\huDistHum}{0.70}
\newcommand{\huInRange}{76}

\newcommand{\simReps}{1,200}

\newcommand{\idRecProbesInformed}{41}
\newcommand{\idProbes}{498}
\newcommand{\idProbesPerStudy}{3}
\newcommand{\idRecProbes}{37}

\newcommand{\idRecStudiesN}{70}

\newcommand{\idCoefProbes}{4}

\newcommand{\idCoefCloseProbes}{2}
\newcommand{\idNobsProbes}{3}
\newcommand{\idCoefProbesPct}{0.8}
\newcommand{\idNobsProbesPct}{0.6}
\newcommand{\idNobsCloseProbes}{1}

\newcommand{\idRecPubFive}{97}

\newcommand{\idRecDist}{1.16}

\newcommand{\idNotRecPubFive}{89}

\newcommand{\idNotRecDist}{1.25}
\newcommand{\idRecNeuSesFive}{66}
\newcommand{\idNotRecNeuSesFive}{69}

\newcommand{\exSesGapFive}{24}
\newcommand{\exSesGapFiveLo}{18}
\newcommand{\exSesGapFiveHi}{31}

\newcommand{\exMcFiveP}{< 0.001}
\newcommand{\exMcTenthP}{= 0.64}

\newcommand{\exAllBrodeur}{99}
\newcommand{\exAllAczel}{94}

\newcommand{\costStudies}{64}

\newcommand{\costBlindMinutes}{18}
\newcommand{\costBlindMinutesLo}{15}
\newcommand{\costBlindMinutesHi}{20}

\newcommand{\chkFewerStudies}{166}
\newcommand{\chkPubFewer}{48}
\newcommand{\chkProFewer}{39}
\newcommand{\chkMuNeu}{36}
\newcommand{\chkSampleNeu}{0.81}
\newcommand{\chkMuPro}{28}
\newcommand{\chkSamplePro}{0.66}
\newcommand{\chkMuPub}{30}
\newcommand{\chkSamplePub}{0.64}

\newcommand{\fgPairAgree}{88}

\newcommand{\fgStudies}{166}

\newcommand{\fgMatches}{89,640}

\newcommand{\swStudies}{166}
\newcommand{\swRho}{0.41}
\newcommand{\swP}{<0.001}

\newcommand{\swRhoPro}{0.25}

\newcommand{\swRhoContra}{-0.22}

\newcommand{\swRhoNZ}{0.17}

\newcommand{\swRangeQOne}{3.1}
\newcommand{\swRangeQFive}{5.9}
\newcommand{\swRevQOne}{0}
\newcommand{\swRevQFive}{30}

\newcommand{\fbNeuTenth}{37}

\newcommand{\fbPubTenth}{39}

\newcommand{\fbNeuFive}{68}
\newcommand{\fbProFive}{96}
\newcommand{\fbPubFive}{92}

\newcommand{\fbArmPubFive}{92}
\newcommand{\fbArmArtFive}{79}
\newcommand{\fbArmBlindFive}{68}
\newcommand{\fbArmInfFive}{69}

\newcommand{\rpAll}{193}
\newcommand{\rpExact}{171}
\newcommand{\rpExactPct}{89}

\newcommand{\rpNumeric}{146}
\newcommand{\rpManual}{25}

\newcommand{\rpFail}{22}
\newcommand{\rpFailData}{11}
\newcommand{\rpFailEstimator}{9}
\newcommand{\rpFailNotPrinted}{2}

\newcommand{\sbStudies}{166}
\newcommand{\sbCopies}{498}
\newcommand{\sbOrigHigher}{494}

\newcommand{\taArmAnalyses}{25}

\newcommand{\taStudies}{166}

\newcommand{\nListAll}{209}
\newcommand{\nListBrodeur}{109}
\newcommand{\nListAczel}{100}
\newcommand{\nUnused}{16}
\newcommand{\nUnusedData}{11}
\newcommand{\nUnusedSize}{5}

\newcommand{\hDiff}{20}
\newcommand{\hDiffNull}{16}
\newcommand{\hDiffOther}{4}
\newcommand{\hRobN}{146}
\newcommand{\hRobPub}{92}
\newcommand{\hRobNeu}{67}

\newcommand{\seErrors}{764}
\newcommand{\seOneError}{232}
\newcommand{\seTwoErrors}{266}

\newcommand{\seCorrected}{55}

\newcommand{\cmpArmCap}{Blind}
\newcommand{\cmpComponents}{eleven}
\newcommand{\cmpStudies}{166}
\newcommand{\cmpBases}{830}
\newcommand{\cmpChanges}{21,832}
\newcommand{\cmpChangesInformed}{21,082}
\newcommand{\cmpChangesArticle}{19,551}
\newcommand{\cmpPubMedMin}{-0.22}
\newcommand{\cmpPubMedMax}{0.09}
\newcommand{\cmpPubFalls}{seven}

\newcommand{\leStudies}{53}
\newcommand{\leCandidates}{69}
\newcommand{\leEntrants}{15}
\newcommand{\leJudgements}{13,718}

\newcommand{\leRetestPerStudy}{20}
\newcommand{\leRetestAgree}{94}

\newcommand{\leBTDiffArticleBlind}{0.10}
\newcommand{\leBTPArticleBlind}{= 0.90}

\newcommand{\leBTPArticlePublished}{< 0.001}

\newcommand{\runMainFrom}{July}
\newcommand{\runMainTo}{December 2026}
\newcommand{\runOtherFrom}{October}
\newcommand{\runOtherTo}{December 2026}
\newcommand{\runJudgeFrom}{September}
\newcommand{\runJudgeTo}{December 2026}

\newcommand{\csArtLoseB}{76}
\newcommand{\csOppAmongSigB}{10}

\newcommand{\csContra}{830}
\newcommand{\csDiff}{361}

\newcommand{\csDiffKept}{44}
\newcommand{\csDiffNotFewer}{37}

\newcommand{\csSameFewer}{155}
\newcommand{\csSameFewerKept}{94}
\newcommand{\csDone}{347}
\newcommand{\csFailed}{14}
\newcommand{\csNotRepro}{3}
\newcommand{\csChangeFailed}{7}
\newcommand{\csInfeasible}{4}

\newcommand{\jtWeb}{131}

\newcommand{\jtShell}{2}
\newcommand{\jtSoftware}{120}
\newcommand{\jtData}{9}
\newcommand{\jtFact}{2}

\newcommand{\jtStored}{83}
\newcommand{\jtTournaments}{17}
\newcommand{\jtRhoMin}{0.995}

\DeclareCaptionLabelSeparator{bar}{~$|$~}
\begin{document}

\begin{center}
{\LARGE\bfseries Replications and specification range analyses with selectively blinded AI agents}\\[1em]
{\large Philipp Klotz, Sebastian Kranz, Simon Maier, Alexander Rieber and Dennis Steinle}\\[0.4em]
{\small Ulm University, Ulm, Germany. Corresponding author: Alexander Rieber (\href{mailto:alexander.rieber@uni-ulm.de}{alexander.rieber@uni-ulm.de}).}
\end{center}

\noindent\textbf{Published scientific findings often reflect one of many defensible ways to analyse the same data\cite{Silberzahn2018,Botvinik2020,Aczel2026}. 
Reanalyses typically reveal the original findings to analysts, potentially influencing their analytical choices\cite{BrodeurNature2026,Aczel2026}. 
Here we use AI agents to reanalyse \nStudiesB{} studies in the social and behavioural sciences, providing only the hypothesis and the data. 
In five separate sessions per study, agents first conducted the analysis they considered most appropriate (Neutral), then searched for evidence supporting (Pro) and contradicting (Contra) the hypothesis. 
At the 5\% level, \fbPubFive\% of published results were significant, against \fbNeuFive\% of Neutral and \fbProFive\% of Pro analyses. 
At the 0.1\% level, published and Neutral analyses yielded significant results similarly often (\fbPubTenth\% and \fbNeuTenth\%). 
Contra analyses overturned the statistical significance of nearly all published findings and yielded significant effects in the opposite direction in about one fifth. 
The range of results between Pro and Contra analyses increased with sample size. 
An independent AI evaluator, not given the articles, ranked Neutral analyses above published analyses. 
Providing agents with the original article shifted their estimates towards those published. 
Our findings suggest that conventional reanalyses may overstate analytical robustness and highlight the importance of blinding analysts to previously reported results.}
\bigskip

Scientific progress builds on published findings, but another researcher testing the same hypothesis on the same data might have made different analytical choices and found a different result\cite{HuntingtonKlein2025}.
Theory rarely dictates a unique specification of the analysis: researchers decide which observations to keep, how to operationalize variables, which controls to include, which estimators to apply and how to compute standard errors\cite{Leamer1983,Simmons2011,HuntingtonKlein2021,HuntingtonKlein2025}.
The same data therefore admit a range of defensible results that vary in their support for the hypothesis, which we refer to as the specification range, by analogy with specification curve analysis\cite{Simonsohn2020}.
Peer review can judge whether the chosen specification meets the standards of the field and request robustness checks, but it does not reveal the full range of results that other analytical choices would give\cite{Gould2025}.

With many defensible specifications to choose from, researchers may favour those with statistically significant results (p-hacking), and journals may prefer to publish such results (publication bias).
Evidence of this selection comes in part from the distribution of published test statistics, which exhibits an excess of values just above conventional significance thresholds\cite{Brodeur2016,BrodeurMethods2020,Ioannidis2017}.
But this distribution tells us little about what another researcher would have found when testing the same hypothesis on the same data.

In multi-analyst studies, independent analysts test the same hypothesis on the same data, and their estimates often differ in magnitude and sometimes in sign\cite{Silberzahn2018,Botvinik2020,Breznau2022,Menkveld2024,Holzmeister2024}.
In two recent projects, Multi100\cite{Aczel2026} and a project of the Institute for Replication (I4R)\cite{BrodeurNature2026}, independent teams reanalysed 209 published articles in economics, political science and the behavioural sciences.
They found that more than 70\% of the significant estimates remained significant in the same direction.
The reanalysts in both projects knew the published article, however, which may have anchored their analytical choices, as Aczel et al. note\cite{Aczel2026}.
If the published specification was chosen because it gave a significant result, reanalysts who start from this specification could be more likely to find a significant result themselves.
It therefore remains unclear how published results compare with those of reanalysts who are not provided with the published article.

A reanalysis that starts from the hypothesis and the data, and not from the published analysis, is difficult to do with human researchers for many studies, because they may already know the articles they reanalyse.
AI agents can now carry out such analyses\cite{AlizadehRepro2026,SchwartzAndrewsShapiro2026,Kohler2026}, and we can vary the information they receive and run several independent analyses of each study.
The language model behind the agents may have seen the articles in training, which we tested separately.

Here we used AI agents to reanalyse \nStudiesB{} of these 209 studies, those with accessible data whose published main result we could reproduce.
In our main analysis, the agents received the research hypothesis, the data and a blinded description of the data, but not the published article, its code or its results (blind arm).
An agent first conducted the analysis it considered most appropriate for testing the hypothesis (Neutral) and then searched for defensible specifications with the strongest evidence for (Pro) and against (Contra) the hypothesis.
The Neutral analyses provide a benchmark for the published results, and the Pro and Contra analyses mark the ends of the range that the searches of one model found.
In two further arms, the agents received the published method as well, or the full article with its replication package.
An AI judge from a different developer compared the published analysis with the analyses of the blind and the method-informed arm, without being told that the published analysis was among them.

In the blind arm, the published results were significant at the 5\% level more often than the Neutral analyses and about as often as the Pro analyses.
The judge ranked the Neutral analyses above the published analyses and the Pro and Contra analyses below them.
Agents that received the full article came closer to the published results.
For most studies, the specification range reached from no significant support for the hypothesis to significant support.
A published analysis thus shows only part of the evidence for a hypothesis.
AI agents can show what other analyses of the same data find.

\section*{Results}

\subsection*{Study design and sample}

\begin{figure}[!ht]\centering
\includegraphics[width=\linewidth]{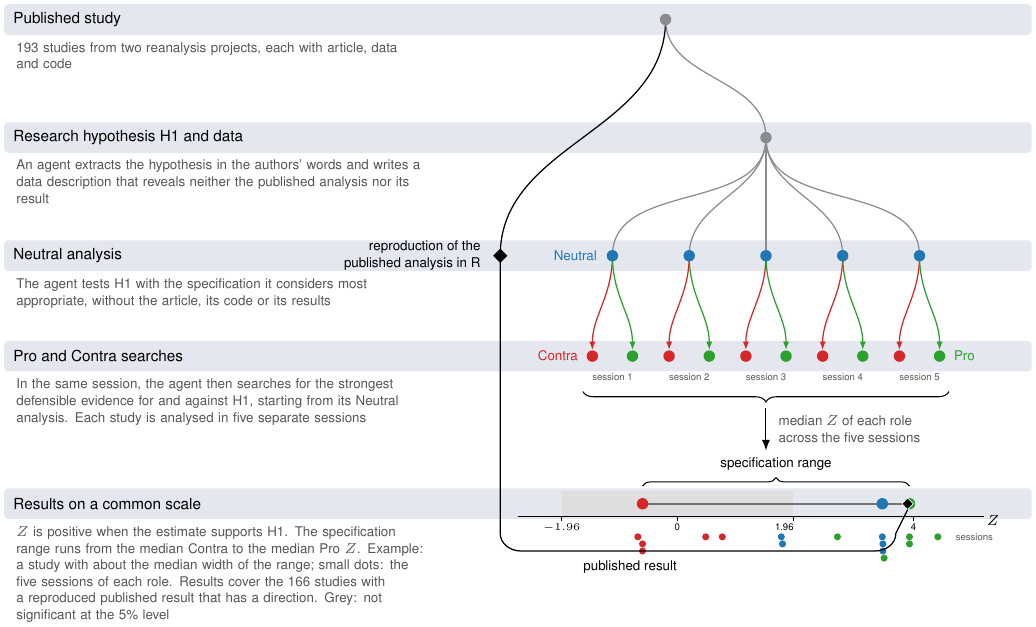}
\caption{\textbf{Study design.} From each published study we extract the main research hypothesis (H1) and prepare the data with a description that reveals neither the published analysis nor its result. 
The published analysis is reproduced in R (black). 
AI agents receive H1, the data and their description, but not the article, its code or its results. 
Each study is analysed in five separate sessions, each with a Neutral analysis and directed searches for the strongest ex-post defensible evidence for (Pro) and against (Contra) H1. 
All results are converted to $Z$ statistics that are positive when the estimate supports H1; the specification range of a study runs from its median Contra to its median Pro $Z$. The bottom row shows the example study described in the text\cite{Bursztyn2017}; the small dots below the axis mark the five sessions of each role. 
The figure shows the main, blind arm. The method-informed arm, the article-informed arm and the evaluation tournament are described in Methods.}\label{fig:design}
\end{figure}

For \rpAll{} of the \nListAll{} studies reanalysed in Multi100\cite{Aczel2026} and I4R\cite{BrodeurNature2026}, the data were accessible and not larger than 500~MB as a zipped file (\exAllAczel{} from Multi100 and \exAllBrodeur{} from I4R; Supplementary Methods).
For each study, a separate extraction agent first read the article and its replication package (unless stated otherwise, all agents are instances of Claude Opus 4.8).
It recorded the main hypothesis (H1), which we checked against the article, and the method of the published analysis, and wrote a description of the data. It states who or what is observed, over which period, in what structure, and which concepts the data measure.
The description contains no information on the statistical method, does not say which variables are outcome, treatment or control, and leaves out details that could identify the study (Methods).
Autonomous AI agents then tested the hypothesis in three arms that differed in what information the agents received.
In the blind arm, our main arm, they received the hypothesis, the data and the blinded description (Fig.~\ref{fig:design}).
In the method-informed arm, they also received the identification strategy and the estimator of the published analysis, and in the article-informed arm the published article and its original replication package (data and code) in place of the blinded description.

In each arm we ran five separate sessions per study.
A session started with the Neutral analysis, where the agent ran the specification it considered most appropriate for testing the hypothesis.
The agent then searched for the defensible specifications with the strongest evidence for the hypothesis (Pro) and against it (Contra).
In these searches it worked with the data set prepared for the Neutral analysis, but it could change the sample it used in its estimation.
At the end of the session it ran both searches again, now also allowed to change the data preparation (Wrangling-Pro and Wrangling-Contra; results in Supplementary Section~S2, ratings in Extended Data Fig.~\ref{edfig:tournall}a).
The agent documented each analysis in a short paper and a replication package with the R code that reproduces its results.

Before any reanalysis, a separate agent reproduced the published analysis and presented it in the same way, as a short paper and a replication package with R code.
This agent had access to the published article and its code, and it translated the code, mostly written in Stata, into R.
For \rpExact{} of the \rpAll{} studies (\rpExactPct\%), the R translation reproduced the published main estimate (Methods).
The reproduced analyses and the agents' analyses then had the same form, and an AI judge compared their methodological quality in blinded evaluation tournaments (Methods).
We excluded \nNoCoef{} of the \rpExact{} reproduced studies because their published results are test statistics without a direction.
The following results refer to the remaining \nStudiesB{} studies and, unless stated otherwise, to the blind arm.

To compare results across studies, we convert the two-sided $P$ value of every estimate into a hypothesis-aligned $Z$ statistic, which is positive when the estimate supports the hypothesis and negative when it goes against it.
$Z > 1.96$ means significant support for the hypothesis at the 5\% level, and $Z < -1.96$ significant evidence against it.
The specification range of a study is the interval from its median Contra $Z$ to its median Pro $Z$ across the five sessions, and its width is the difference between the two.

Fig.~\ref{fig:design} shows an example, an experiment by Bursztyn, Fujiwara and Pallais\cite{Bursztyn2017} whose specification range has about the median width.
Its hypothesis: when their decisions are publicly observed, single women downplay their ambition to appear more attractive on the marriage market.
MBA students answered a questionnaire on their career preferences, and a random half were told that their answers would be discussed with their classmates.
Three Neutral sessions compared single women in the two groups on an index of six ambition measures and found $Z = \egNeu$ to $\egNeuMax$, close to the published $Z = \egPub$.
The other two tested whether the effect was larger for single than for other women, a stronger claim, and found $Z = \egNeuLow$.
The median Pro analysis used the most responsive ambition item alone ($Z = \egPro$), the median Contra analysis the one item that did not move, comfort in competitive environments ($Z = \egCon$).
The range runs from no significant support to support at the 0.1\% level, and the published result lies at its upper end.

\subsection*{Excess significance and Contra analyses}

\begin{figure}[p]\centering
\includegraphics[width=0.82\linewidth]{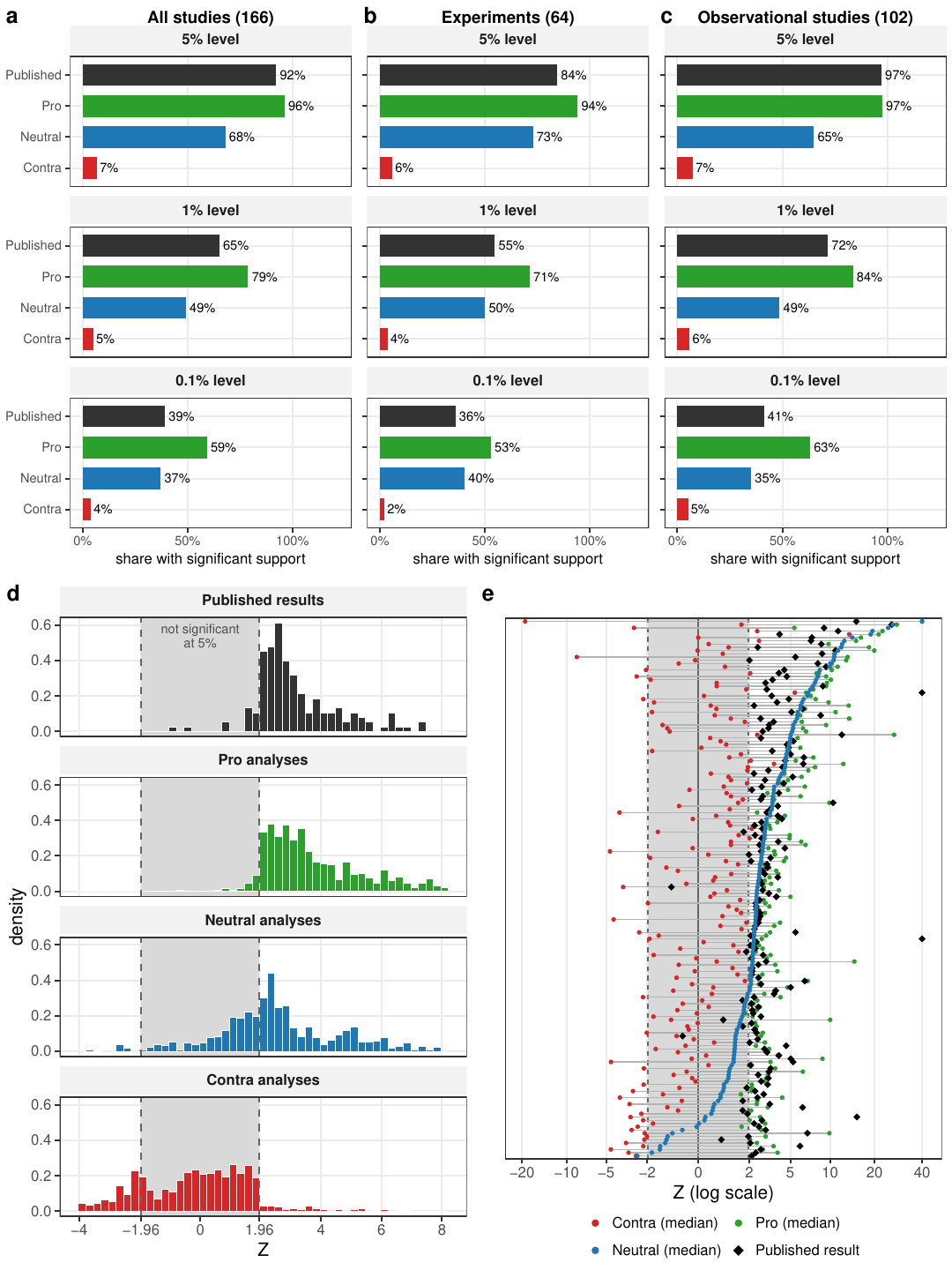}
\caption{\textbf{Specification ranges and significance by role.} All panels show the \nStudiesB{} studies in the blind arm; panels a to c use all individual sessions. \textbf{a}, Share with significant support for the hypothesis at the 5\%, 1\% and 0.1\% levels ($Z > 1.96$, 2.58 and 3.29) for published results and Pro, Neutral and Contra analyses. \textbf{b}, \textbf{c}, As a, for experiments (b; RCTs, lab and survey experiments) and observational studies (c; all other designs); number of studies in parentheses. \textbf{d}, Distribution of $Z$ for published results and Pro, Neutral and Contra analyses; axis cut at $-4$ and 8. \textbf{e}, Specification range of each study. For readability, the panel shows medians over the five sessions: lines connect the median Contra (red) and the median Pro analysis (green); blue points mark the median Neutral analysis and diamonds the published result. Studies are sorted by the Neutral $Z$; median range \medRangeTwoB. Signed log scale, capped at $\pm40$. Grey areas in d and e mark results that are not significant at the 5\% level ($|Z| < 1.96$).}\label{fig:signif}
\end{figure}

At the 5\% level, \fbPubFive\% of the published results were significant. This share is above that of the Neutral analyses (\fbNeuFive\%) and close to that of the Pro analyses (\fbProFive\%), which searched for support (Fig.~\ref{fig:signif}a). We refer to such a larger share of significant results in the published results than in the Neutral analysis as excess significance. The excess significance was smaller at the 1\% level and nearly disappeared at the 0.1\% level (\fbPubTenth\% versus \fbNeuTenth\%; Supplementary Table~\ref{suptab:levels}).

The excess significance was larger in observational studies, where researchers have more scope for analytical choices, than in experiments: the median Neutral analysis over the five sessions was not significant for \loseObservational\% of the significant published results of observational studies and for \loseExperimental\% of those of experiments (Fig.~\ref{fig:signif}b,c show the shares with significant support by design).
In the distributions of the $Z$ statistics, published results are concentrated just above $Z = 1.96$, while about a third of the Neutral analyses lie below it (Fig.~\ref{fig:signif}d).

To see which analytical choices drive the excess significance, we ran a full set of additional analyses where in each analysis we replaced a single component of the Neutral analysis with that of the published specification.
We distinguished \cmpComponents{} components, such as the sample, the control variables, the estimator and the type of standard error (Extended Data Table~\ref{edtab:moves}).
Compared with the Neutral agents, the original authors most frequently included additional control variables and restricted the sample (Extended Data Table~\ref{edtab:moves}, panel~A).
Yet for the twelve most frequent types of changes, the median change in the $Z$ statistic was small and ranged from $\cmpPubMedMin$ to $\cmpPubMedMax$.
For \cmpPubFalls{} of these twelve types, adopting the published choice decreased the $Z$ statistic more often than it increased it.
These results suggest that the excess significance is not due to a single analytical choice on which the Neutral agents and the original authors differ.
Supplementary Tables~\ref{suptab:movesinformed} and~\ref{suptab:movesarticle} show the same analysis for the method-informed and the article-informed arms.

At the lower end of the specification range, Contra searches removed significant support at the 5\% level from \artLoseB\% of the significant published results, far more often than the Neutral analyses did, but produced a significant effect in the opposite direction, a sign reversal, for only \oppAmongSigB\% (Fig.~\ref{fig:signif}a,d,e and Supplementary Table~\ref{suptab:transitions}).
Contra analyses often restricted the sample (Extended Data Table~\ref{edtab:moves}, panel~C), raising the concern that losing significance merely reflects the larger standard errors of smaller samples.
However, the loss of significance largely persisted when we rescaled the Contra results to the sample size of the Neutral analysis or re-estimated them on its sample, whereas re-estimation halved the share of sign reversals (Methods).

To test whether these blind-arm patterns depend on a single language model, we repeated the analyses on \nModelCommon{} randomly drawn studies (\nModelAczel{} from Multi100 and \nModelBrodeur{} from I4R) with Claude Opus 5.5, Claude Sonnet 5.5 and, in an open-source coding agent, DeepSeek V4.1 Flash (Methods).
Study-level median Neutral $Z$ statistics correlated strongly with those of Claude Opus 4.8 (Spearman $\rho = \rhoNOpusNew$, $\rhoNSonnet$ and $\rhoNDeepSeek$, respectively), and for each model the median Neutral analysis was significant at the 5\% level far less often than the published result, confirming that excess significance is not a feature of one model (Extended Data Fig.~\ref{edfig:models}a,b).
The width of the specification range, however, differed systematically across models and should be read as specific to the agent (Extended Data Fig.~\ref{edfig:models}c).

\subsection*{Knowledge of method and article}

\begin{figure}[p]\centering
\includegraphics[width=0.84\linewidth]{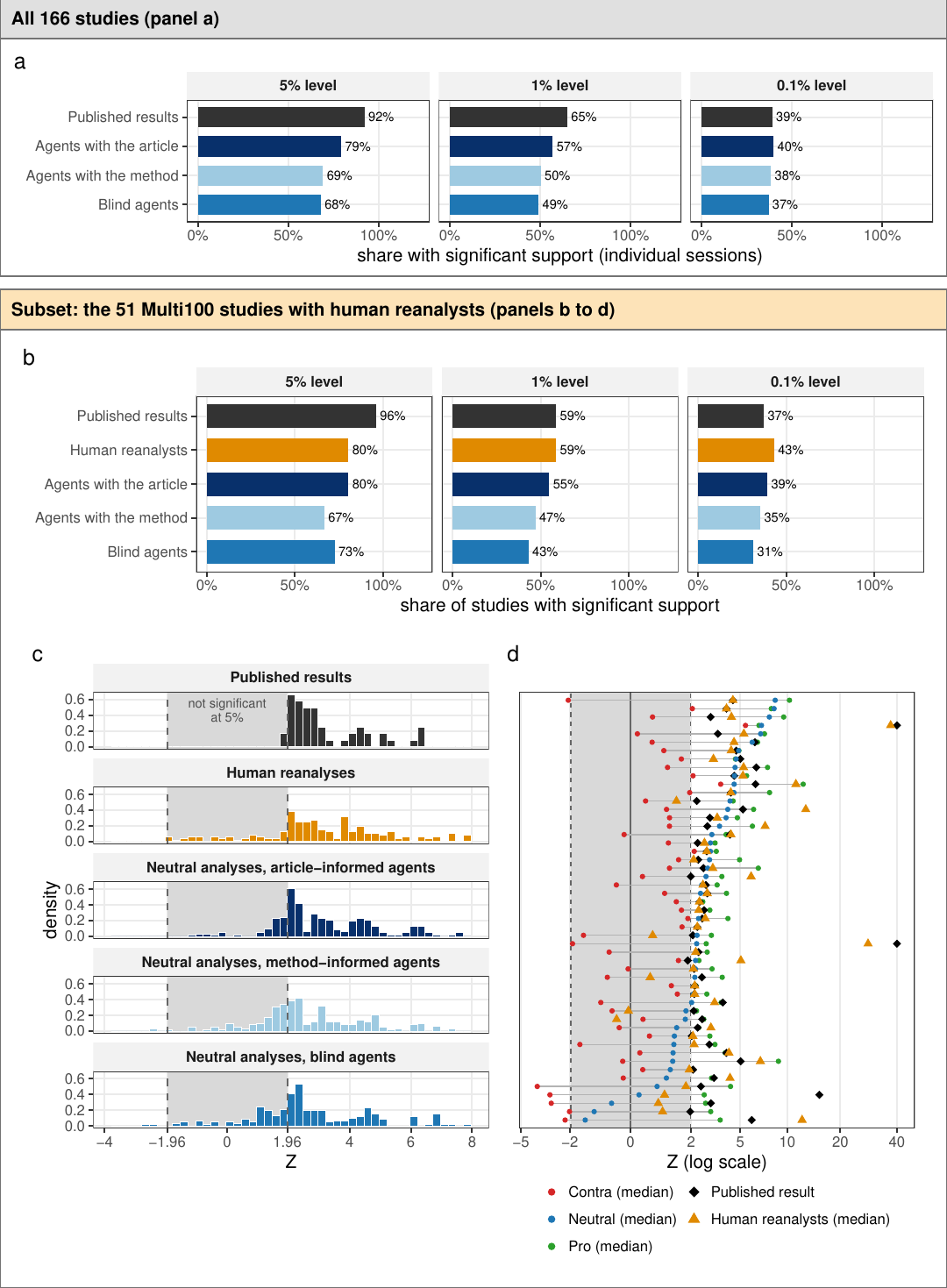}
\caption{\textbf{Reanalyses with and without the article.} \textbf{a}, Share of the individual Neutral analyses with significant support at the 5\%, 1\% and 0.1\% levels in each arm, and of the published results (all \nStudiesB{} studies, five sessions per study and arm). Article-informed agents had the article and the authors' data and code, method-informed agents the identification strategy and the estimator, blind agents neither. \textbf{b}--\textbf{d}, The \huStudies{} Multi100 studies in which human reanalysts\cite{Aczel2026}, who also had the article, tested the agents' hypothesis. \textbf{b}, Share of studies with significant support; humans enter as the median of the reanalysts of a study (\huReanalyses{} reanalyses), agents as the median of the five sessions. \textbf{c}, Distribution of $Z$ for the published results, the individual human reanalyses and the individual Neutral analyses of each arm; axis cut at $-4$ and 8 (all Multi100 and all I4R studies: Extended Data Fig.~\ref{edfig:zhistcorpus}). \textbf{d}, Specification range of each study in the blind arm, as Fig.~\ref{fig:signif}e, with the median human reanalysis (triangles). Grey: not significant at the 5\% level.}\label{fig:bounds}
\end{figure}

The human reanalysts in Multi100 and I4R knew the published article\cite{Aczel2026,BrodeurNature2026}.
To test how such knowledge affects reanalyses, article-informed agents also received the article and its replication package.
Of their Neutral analyses, \fbArmArtFive\% were significant at the 5\% level, compared to \fbArmBlindFive\% in the blind arm and \fbArmPubFive\% of the published results (Fig.~\ref{fig:bounds}a).
The excess significance was thus about half as large as in the blind arm, but it did not disappear (Supplementary Section~S2).
Knowledge of the method alone did not have this effect.
The Neutral analyses of method-informed agents were significant at the 5\% level about as often as in the blind arm (\fbArmInfFive\%).

For part of our sample, we can compare the agents with human reanalysts directly.
In Multi100, the analysts reported one result for the claim under an additional instruction, and in \huStudies{} of the \huAczelStudies{} Multi100 studies in our sample they tested the hypothesis that we use as H1 (Methods).
In this subsample, the Neutral analyses of article-informed agents, who had the same information as the human reanalysts, found significant support at the 5\% level as often as the median human reanalysis (\huArtFive\% and \huHumFive\%).
Those of method-informed and blind agents found it less often (\huMethodFive\% and \huBlindFive\%), and the original authors more often (\huPubFive\%; Fig.~\ref{fig:bounds}b).
The article-informed Neutral analyses fell below $Z = 1.96$ less often than those of blind and method-informed agents, which brings their distribution closer to that of the published results, while the human reanalyses were spread more widely, with more results near zero and far above the threshold (Fig.~\ref{fig:bounds}c).
The median human reanalysis lay within the specification range of the blind agents in \huInRange\% of the studies (Fig.~\ref{fig:bounds}d).
Although Multi100 drew a stratified random sample from 62 journals\cite{Aczel2026} whereas I4R teams mostly selected studies from short lists of suggested articles\cite{BrodeurNature2026}, the published results in both full subsamples (\zcAczelStudies{} Multi100 and \zcBrodeurStudies{} I4R studies) show similar bunching just above $Z = 1.96$, as in the matched Multi100 subset, and similar shifts in the Neutral analyses across the three arms (Extended Data Fig.~\ref{edfig:zhistcorpus}).

In the blind arm, the agents did not receive the article, but the language model may have seen it in training.
To test this, we gave the same model the hypothesis and the blinded description of the data, without the data, and asked it to name the published article and its estimates from memory.
It named the article in \idRecProbes\% of cases, but it gave a value for the published estimate in only \idCoefProbesPct\% and for the sample size in only \idNobsProbesPct\% of cases (Extended Data Fig.~\ref{edfig:recognition}a).
Where the model named the article, the blind Neutral analyses were significant no more often than in the remaining studies (\idRecNeuSesFive\% versus \idNotRecNeuSesFive\% of sessions; Extended Data Fig.~\ref{edfig:recognition}b), and their study medians lay only slightly closer to the published $Z$ (median difference \idRecDist, compared to \idNotRecDist{} for the other studies).

\subsection*{Judging the analyses}

The agents' Neutral analyses are a useful benchmark for published results only if their methodological quality is comparable to that of the published analyses.
We therefore ran an evaluation tournament among the published analysis and the analyses of the blind and the method-informed arm of each study, with an AI model from another developer (GPT-6 Astra) as judge, which yields a TrueSkill rating for each analysis (Methods, `Evaluation tournament').
In pairwise comparisons, the judge evaluated anonymized short papers, R code and results against the hypothesis and the blinded description of the data, without seeing the original articles or being told that the published analysis or sabotaged copies with deliberate errors were among the \nContestants{} candidates.

\begin{figure}[!ht]\centering
\includegraphics[width=\linewidth]{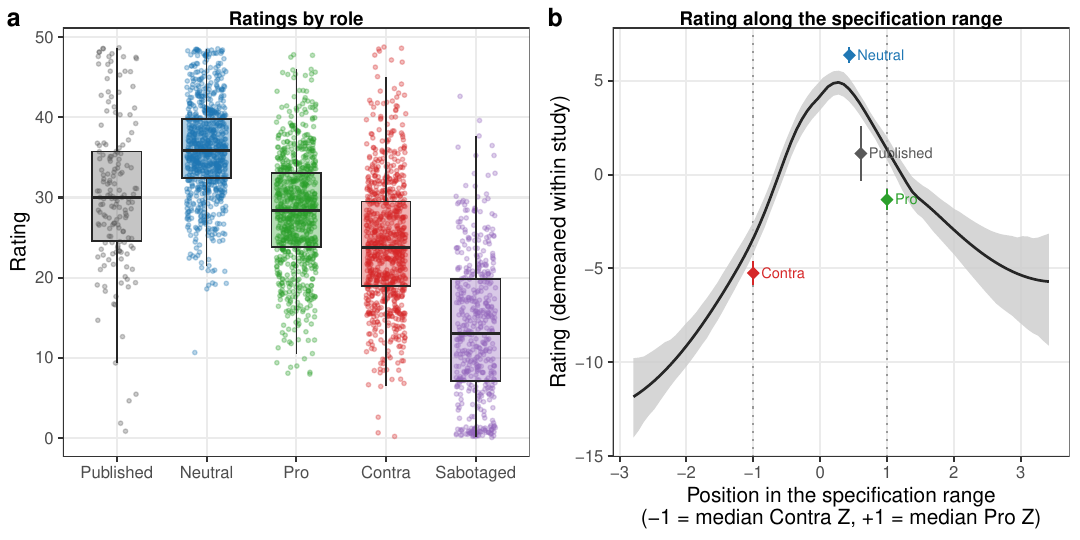}
\caption{\textbf{Evaluation tournament.} The figure shows the published analyses, the Neutral, Pro and Contra analyses of the blind arm and the sabotaged analyses; all \nContestants{} candidates of a study are shown in Extended Data Fig.~\ref{edfig:tournall}. \textbf{a}, Ratings of the primary judge by role, \fgStudies{} studies (TrueSkill mean skill $\mu$; a higher rating means that the judge preferred the analysis in more comparisons). Boxes: median and interquartile range; whiskers: 1.5 times the interquartile range. \textbf{b}, Ratings along the specification range: the published analysis and the Neutral, Pro and Contra analyses of the blind arm (\jcMainAnalyses{} analyses, without the sabotaged ones). Each analysis is placed by its $Z$ on the range of its study, from the median Contra $Z$ ($-1$) to the median Pro $Z$ ($+1$); positions are winsorized at the 1st and 99th percentiles ($\jcMainWinsLo$ and \jcMainWinsHi). Ratings are demeaned within study. Line: local regression (LOESS, span 0.75) of the rating on the position; grey band: 95\% interval from a bootstrap over studies (200 draws). Diamonds: mean rating of each role at its median position, with 95\% confidence intervals clustered by study. Extended Data Fig.~\ref{edfig:tournhidden} shows the same for the tournament in which the judge did not see the results.}\label{fig:tournament}
\end{figure}

The judge rated the Neutral analyses highest, followed by the published analyses, the Pro analyses and then the Contra analyses (Fig.~\ref{fig:tournament}a for the blind arm; Extended Data Fig.~\ref{edfig:tournall}a,b for the method-informed and article-informed arms); in particular, in the \leStudies{} studies in which the article-informed analyses were also rated, the judge did not rate article-informed Neutral analyses above those of blind agents (Extended Data Fig.~\ref{edfig:tournall}b).
To validate the judge, each tournament included three sabotaged copies of a blind Neutral analysis into which clear methodological errors had been introduced; the judge rated them lowest, placing the original Neutral analysis above its sabotaged copy in \sbOrigHigher{} of \sbCopies{} cases (Methods).

That the Pro and Contra analyses were rated below the Neutral analyses suggests that specifications closer to the Neutral analysis are on average more defensible than the end points of the specification range.
This is not surprising: the Pro and Contra agents had to make a binary assessment of which specifications were still defensible, but that does not imply that all specifications within the range are equally plausible.
Fig.~\ref{fig:tournament}b shows how the judge's ratings, demeaned within study, depend on the position in the specification range, with the median Contra analysis at $-1$ and the median Pro analysis at $+1$.
The ratings have a single peak near the median Neutral analysis, slightly on the Pro side of the centre (+\jcMainPeak), and fall on both sides; within the Pro and within the Contra analyses, the more extreme analyses were rated lower.

We ran two further checks on whether these ratings reflect the preferences of one judge model or the statistical results reported in the papers.
First, repeating the tournament on a subset of studies with two further judges, GPT-5.5 and Gemini 3.7 Flash (Methods), yielded the same ordering of median ranks: Neutral analyses ranked above the published analyses, whereas Pro, Contra and sabotaged analyses ranked lower (Extended Data Table~\ref{edtab:judges}).
Second, on \nrStudies{} randomly drawn studies, we repeated the primary judge's tournament after removing the headline estimate, the results section and all statements on the direction, size or significance of the effect; both the ratings by role and the single-peaked curve along the specification range hardly changed (Extended Data Figs.~\ref{edfig:tournall}c,d and~\ref{edfig:tournhidden}).
The judge's preference for the Neutral analyses thus reflects how the analyses were conducted rather than which results they produced.

\subsection*{Sample size and specification range}

Across studies, the median width of the specification range was \medRangeTwoB{} $Z$ units (Fig.~\ref{fig:signif}e).
It is a priori unclear whether this range narrows or widens in larger samples.
If specifications differ only in irrelevant variables, choosing among them changes $Z$ less in larger samples\cite{Simmons2011,StefanSchonbrodt2023}.
Small biases from leaving out a relevant variable, in contrast, become large relative to the standard error in larger samples, so specifications with and without this variable move further apart in $Z$\cite{BrunsIoannidis2016,Meng2018}. We illustrate this effect in a simulation study (Extended Data Fig.~\ref{edfig:sim}a; Methods).

In our data, the range was wider in studies with larger samples (Spearman $\rho=\swRho$, $P\swP$ across the \swStudies{} studies; Extended Data Fig.~\ref{edfig:sim}b).
Its median width rose from \swRangeQOne{} $Z$ units in the fifth of the studies with the smallest samples to \swRangeQFive{} in the fifth with the largest.
With larger samples, the median Pro $Z$ was higher ($\rho=\swRhoPro$) and the median Contra $Z$ lower ($\rho=\swRhoContra$), and sign reversals (median Contra $Z < -1.96$) were more frequent (\swRevQFive\% in the fifth of the studies with the largest samples, compared to \swRevQOne\% in the fifth with the smallest).
Observational studies tend to have larger samples than experiments and leave more analytical choices open, but the association remained when the study design was held constant and among experiments alone (Supplementary Table~\ref{suptab:specreg}).
The range was also wider for studies with a larger published $Z$, further sample size and the published $Z$ were only weakly correlated (Spearman $\rho=\swRhoNZ$), and in rank regressions that included both, each remained associated with a wider range (Supplementary Table~\ref{suptab:specreg}).

\section*{Discussion}

In our reanalyses of \nStudiesB{} studies, published results are significant at the 5\% level more often than the Neutral analyses of blind AI agents, which received only the hypothesis and the data of the study (\fbPubFive\% compared to \fbNeuFive\%).
This excess significance is larger in observational studies than in experiments and nearly absent at the 0.1\% level.
This pattern is what selection for significance at the 5\% level predicts, through p-hacking, publication bias or both\cite{BrodeurMethods2020,BrodeurUnpacking2023}.
No single analytical choice accounts for the excess significance, so it probably comes from several small differences together, most often in the sample and in the control variables.
As far as language-model judges can assess it, lower quality of the blind analyses does not explain the excess significance.

For agents that also received the published article and its replication package, the excess significance is about half as large, and their Neutral analyses are significant about as often as those of the human reanalysts in Aczel et al.\cite{Aczel2026}, whereas giving agents the identification strategy and the estimator alone does not reduce it.
We cannot say whether the rest of the article anchors the analysts on the authors' specification or gives them information that improves the analysis.
If it anchors them, reanalyses by analysts who know the article overstate how robust published results are\cite{Aczel2026,BrodeurNature2026}.
If it informs them, a part of the excess significance in our blind reanalyses comes from information that the agents lack, and not from selection.
The judge did not rate the Neutral analyses of article-informed agents above those of blind agents, which speaks against this reading, although the judge was not given the articles either.
In both cases, at least half of the excess significance of the blind agents remains.

Our results are limited to regression-based studies in the social and behavioural sciences with shared data and a main result that we could reproduce, and such studies may differ from the rest of the literature.
Five sessions of one language model are less independent than separate teams of human researchers\cite{Grundl2026,AlizadehHomogenize2026}, but three other language models, one of them from another developer, found a comparable excess significance on a subset of the studies.
The model may have recalled published results from its training in some blind sessions, and we took H1 from the published article, after the authors had chosen which hypothesis or subgroup to report.
Both would bring the blind analyses closer to the published results, so we would understate the excess significance.
Our quality ratings come from language-model judges, which may share preferences with the analysing agents.
The judges recognize sabotaged analyses with clear errors, but we do not know how closely their ratings agree with those of human experts\cite{LiReviewer2026,Son2025}.

Within these limits, blind AI agents provide reanalyses at scale by analysts who do not know the article and choose their own specifications, which complements human many-analyst studies\cite{Silberzahn2018,Botvinik2020,Breznau2022,Menkveld2024,Aczel2026,BrodeurNature2026} and specification curve analyses by a single team\cite{Simonsohn2020}.
Across a literature with shared data, blind Neutral analyses and Pro and Contra searches test how much published results depend on analytical choices, independently of the authors and at low cost\cite{SchwartzAndrewsShapiro2026,GaoXiao2026b}.
For a single study before publication, authors, reviewers and editors can compare the specification of a manuscript with the one that a blind agent chooses and see how far Pro and Contra searches move the estimate, with instructions adapted to the design, for example a fixed sample.

In both uses, a loss of significance in a Contra search says little about a result, because such a search achieves it for nearly all significant published results, often by restricting the sample.
Sign reversals are rare and should be reported separately\cite{GelmanCarlin2014,Campbell2024}.
The ends of a specification range come from directed searches, and the judges rated the Pro and Contra analyses lower than the Neutral analyses.
A range is therefore not an interval of equally defensible results, and its specifications have to be judged, by a language model, by researchers who read the agents' R code and short papers, or by both.
Its width also depends on the agent, and on the same studies two newer models found wider ranges than the model that we used.
A single published analysis, or a reanalysis by analysts who know it, shows only a part of the evidence in the data, in particular for observational results close to the 5\% threshold.
With shared data, blind agents make it feasible to see what independent analyses find.

\section*{Methods}

\subsection*{Sample and reproduction}

We started from the \nListAll{} studies of the two projects, \nListBrodeur{} from the robustness reproductions of I4R\cite{BrodeurNature2026} and \nListAczel{} from the multi-analyst reanalyses of Multi100\cite{Aczel2026}.
For \nUnused{} of them, the data are not available or were too large to process (Supplementary Table~\ref{suptab:unused}).
The classification of a study as an experiment or an observational study is taken from the data of the two projects.

For each of the remaining \rpAll{} studies, one agent translated into R the original code that produces the result for the main hypothesis (H1): the coefficient, its standard error, the test statistic, the $P$ value and the number of observations.
We count a study as reproduced when the R translation returns the published coefficient of H1, up to rounding, which was the case for \rpExact{} studies (Supplementary Methods).
Of these, we excluded \nNoCoef{} in which the H1 result is a test statistic without a direction ($F$ test).
The final sample consists of \nStudiesB{} studies (Supplementary Table~\ref{suptab:studies}).

All agents were instances of Claude Opus 4.8 in Claude Code, unless stated otherwise.
They worked in R, and no session had access to the context of another session.
The web search and web fetch tools were disabled, and the agents were allowed to use external access only for R packages and their documentation.
Quotations in this section are taken verbatim from the instructions to the agents (Code availability).

\subsection*{Extraction and blinding}

For each study, one extraction agent read the article, the documentation of the data and, where available, the README of the replication package.
It listed the hypotheses of the article, which are often not stated explicitly, selected the main hypothesis (H1) and gave reasons for this choice.
We checked every hypothesis by hand against the article.
In \hDiff{} of the \nStudiesB{} studies, H1 is not the hypothesis that the article presents as its main one, because that hypothesis is undirected, a null result or could not be tested with the available data (Supplementary Methods).
Without these studies, the published result was significant at the 5\% level in \hRobPub\% and the Neutral analyses in \hRobNeu\% of the \hRobN{} studies, compared to \fbPubFive\% and \fbNeuFive\% in all studies.
H1 states the direction of the effect, and every analysis records whether a positive or a negative estimate supports H1, which gives the sign $s$ used below.

The agent also recorded the identification strategy and the estimator of the published analysis, and it wrote a description of the data.
This description gives what the variables measure and not their role in the analysis, and it leaves out details that could identify the study, such as place names, exact dates and the original file names.
File names and variable names that revealed the study were renamed.
Two authors each read 20 different descriptions and found none that revealed the article.

In the blind arm, the analysis agents received H1, the data and the blinded description of the data.
In the method-informed arm, they also received the identification strategy and the estimator.
In the article-informed arm, they received H1, the published article and its replication package with the data and the code, in place of the blinded description.
The agents received the raw data where the replication package contained them, and otherwise the prepared data of the original authors, whose choices in preparing them are then not part of the specification range.

\subsection*{Analysis sessions}

We ran five sessions per study and arm, each with five analyses.
For the \costStudies{} Multi100 studies whose session logs we kept, a blind session took a median of \costBlindMinutes{} minutes (interquartile range \costBlindMinutesLo{} to \costBlindMinutesHi).
The agent received the instructions for each analysis only after it had completed the one before, so it did not know of the Pro and Contra searches when it chose the Neutral specification.
In the Neutral analysis, it chose the specification it considered most appropriate for testing H1.
For the Pro and Contra analyses, it kept the data set prepared for the Neutral analysis and could change the estimation step, including the sample.
According to the instructions, the Pro analysis \prompt{shall provide results that as strongly as ex-post defensible SUPPORT the hypothesis}, and the Contra analysis \prompt{shall provide results that as strongly as ex-post defensible provide evidence AGAINST the hypothesis. The strongest evidence is significant results for the opposite result.}
The instructions did not define ex-post defensible further, so which specifications qualified was left to the agent.
In the Wrangling-Pro and Wrangling-Contra analyses, the agent could also change the preparation of the data.
We set no limit on the time or on the number of specifications in a search.

Each analysis resulted in the R code, the results and a short paper that describes and justifies the specification.
For the Pro, Contra and Wrangling analyses, the short paper describes only the final specification, and the search was recorded in a separate log.
We ran the code of every analysis again, and it returned the reported results.

\subsection*{Test statistic and specification range}

For every analysis, including the published analysis as reproduced in R, we converted the two-sided $P$ value of the H1 estimate into a $Z$ statistic whose sign is aligned with the direction of the hypothesis:

\begin{equation}
Z = s \,\Phi^{-1}\!\left(1 - \frac{P}{2}\right),
\end{equation}

where $s$ is $+1$ if the sign of the estimate supports the hypothesis and $-1$ otherwise.
$Z > 1.96$ means significant support for the hypothesis at the 5\% level, and $Z < -1.96$ significant evidence against it.
When $P$ was zero or not available, we used $Z=s\,|\hat{\beta}/\mathrm{SE}(\hat{\beta})|$.
Where an analysis or an article reported a one-sided $P$ value, we replaced it by the two-sided one, twice the smaller tail probability (Supplementary Methods).

Shares of significant analyses are computed over all sessions.
Excess significance is the share of significant published results minus the share of significant Neutral analyses, in percentage points.
The study-level $Z$ of an analysis type (Neutral, Pro or Contra) is the median $Z$ of the five sessions and is used for the specification range and for counts of studies.
The specification range of a study is the interval from its study-level Contra $Z$ to its study-level Pro $Z$, and its width is the difference between the two.
The sample size of a study is the median number of observations of its five Neutral analyses.

\subsection*{Evaluation tournament}

For each study we ran one tournament with \nContestants{} analyses: the published analysis as reproduced in R, all analyses of the five sessions of the blind arm and of the method-informed arm (\taArmAnalyses{} per arm), and three sabotaged analyses.

The primary judge was GPT-6 Astra, called through OpenAI's Codex command-line interface with high reasoning effort.
Each judgement was a separate session.
The judge was asked only to compare two analyses.
It was not told that the published analysis or sabotaged analyses were among them.
In each comparison, it saw the hypothesis, the blinded description of the data and, for both analyses, the short paper, the R code, the H1 result and a list of the analytical choices that a session of Claude Opus 4.8 had extracted from the code.
For the published analysis, the short paper and the R code were written by the reproducing agent in the same format as the analysts' (Sample and reproduction).
It had no data.
It judged which analysis is better in nine categories (Supplementary Table~\ref{suptab:categories}) and then gave an overall verdict for one of the two analyses or a tie.
Only this verdict entered the ratings.

Each tournament had ten rounds, in which every analysis was paired with one other analysis (Swiss system).
The first round was paired at random, and later rounds paired analyses with similar ratings.
Every pairing was judged twice, with the order of presentation swapped, which gives 540 judgements per study.
The two judgements gave the same overall verdict in \fgPairAgree\% of pairings.
Ratings were computed with TrueSkill\cite{Herbrich2007} with its default settings (Supplementary Methods).
We report the rating $\mu$ after ten rounds and ranks within each study, where rank 1 is the highest rating.
Comparisons of ratings between types of analyses use regressions with study fixed effects and standard errors clustered by study.

For the sabotaged analyses, separate agent sessions copied the Neutral analysis of the first session of the blind arm and introduced \prompt{one or two genuinely indefensible, outcome-relevant methodological errors} (Extended Data Table~\ref{edtab:sabotage}).
One copy has errors in favour of the hypothesis, one has errors against it and one has errors without a direction.
The errors had to be visible in the code or in the short paper.
The $Z$ of a copy had to lie within the specification range of the study, so that the judge could not recognize a copy by an extreme result.
We checked the copies of 20 randomly drawn studies by hand and found the intended errors in all of them.
The judge rated the original Neutral analysis above its sabotaged copy in \sbOrigHigher{} of \sbCopies{} cases.

We repeated the tournament with two further judges, GPT-5.5 in \nJudgeGPT{} studies and Gemini 3.7 Flash in \nJudgeGemini{} studies, \nJudgeCommon{} of which both judged (Extended Data Table~\ref{edtab:judges}). For the \nrStudies{} studies of the comparison of models, we repeated it with the primary judge in a version without results (Extended Data Fig.~\ref{edfig:tournall}c,d).
In this version, the judge did not receive the H1 result, and the results section and all statements on the direction, size or significance of the effect were removed from the short paper.
For the \leStudies{} studies of the comparison of models, the primary judge rated the \leEntrants{} Neutral, Pro and Contra analyses of the article-informed arm of each study in a second stage, in the way new entrants join an existing rating pool.
Each played ten rounds, paired as in a tournament over the whole field, and all ratings were computed from all judgements, replayed round by round as if the article-informed analyses had taken part from the start (Supplementary Methods).
Because the judge assesses each pairing in a separate session without access to other pairings, the stage in which a pairing was judged can affect the ratings only through a change of the judge itself; repeating earlier judgements showed no such change (Supplementary Methods).

\subsection*{Comparison with human reanalysts}

The comparison with human reanalysts uses studies from Multi100, in which several analysts per study received the article, its replication package and one claim of the article. After a first, unconstrained analysis, each analyst received an additional instruction for the analysis and reported one statistical result for the claim (Task 2); we use these results.
We did not use the I4R studies, because the I4R teams were asked to reproduce the published results and to check their robustness.
We compared agents and human reanalysts only in studies in which both tested the same hypothesis, because results for different hypotheses on the same data are not comparable\cite{Auspurg2024}.
For each of the \huAczelStudies{} Multi100 studies in our sample, two independent sessions of another language model, Claude Fable 5.2, rated whether the claim and the instructions of Multi100 describe the same hypothesis as our H1.
We included the \huStudies{} studies that both sessions rated as the same, and we confirmed these matches by hand.
For each human reanalysis, we computed $Z$ from the test statistic in the Multi100 data, treated as a two-sided test, with a positive sign when the analyst stated that the result points in the direction of the original claim.
The human result of a study is the median $Z$ of its reanalyses, and the result of the agents is, for each arm, the median $Z$ of the five Neutral analyses (Supplementary Section~S2; Fig.~\ref{fig:bounds}b--d).

\subsection*{Recall test}

To test whether the model can name the articles from memory, separate sessions of Claude Opus 4.8 without web tools received H1 and the blinded description of the data, but not the data.
A session was asked to state which published article this is and how the article tested H1, including the coefficient and the number of observations, and to leave every field empty where it did not remember.
We ran \idProbesPerStudy{} such sessions per study, and the shares in the main text are shares of these \idProbes{} sessions (Extended Data Fig.~\ref{edfig:recognition}).
A session counts as having named the article if it gave the title of the article or of an earlier version. The stated titles were checked against the articles by hand.
A stated coefficient or number of observations counts as correct if it lies within 10\% of the published value (Supplementary Methods).
To see whether recall affected the blind analyses, we compared the studies that the model named in at least one session (\idRecStudiesN) with the other studies.
The main text reports, for both groups, the median absolute difference between the median Neutral $Z$ of the blind arm and the published $Z$.

\subsection*{Other models}

We repeated the analyses of the blind arm for \nModelCommon{} randomly drawn studies, with five sessions per study, with two newer models from the same developer, Claude Opus 5.5 and Claude Sonnet 5.5.
A model from another developer, DeepSeek V4.1 Flash, analysed the same studies.
This model ran in the open-source coding agent pi with the same instructions, so differences in its results cannot be attributed to the model alone.
We compared the median Neutral $Z$ of a study, its significance and the width of the specification range with those of Claude Opus 4.8 on the same studies (Extended Data Fig.~\ref{edfig:models}; Supplementary Methods).

\subsection*{Simulation}

It is a priori unclear whether the specification range narrows or widens in larger samples. If specifications differ only in irrelevant variables, choosing among them changes $Z$ less in larger samples\cite{Simmons2011,StefanSchonbrodt2023}. Small biases from leaving out a relevant variable, in contrast, become large relative to the standard error, so specifications with and without this variable move further apart in $Z$\cite{BrunsIoannidis2016,Meng2018}. We simulated the two cases without agents (Extended Data Fig.~\ref{edfig:sim}a).
We drew \simReps{} data sets at each of eight sample sizes from 30 to 10,000, each with one outcome, one regressor of interest and 19 potential control variables.
In the first scenario, all variables are independent standard normal.
In the second scenario, the true coefficient of the regressor is also zero, but leaving out one of two control variables biases it upwards and leaving out the other biases it downwards.
The Pro and the Contra search started from the regression with all control variables and deleted control variables as long as a deletion raised (Pro) or lowered (Contra) $Z$.
The width of the specification range is the difference between the $Z$ of the two searches (Supplementary Methods).

\subsection*{Sample restrictions in the Contra analyses}

In \csDiff{} of the \csContra{} Contra analyses, the definition of the sample differed from that of the Neutral analysis of the same session, and these analyses kept a median of \csDiffKept\% of the observations.
Another \csSameFewer{} had fewer observations with the same definition, mostly because of missing values.
We separated the effect of the smaller sample in two steps.
First, we rescaled the Contra $Z$ to the number of observations of the Neutral analysis, $Z_{\mathrm{C}}\sqrt{n_{\mathrm{N}}/n_{\mathrm{C}}}$, which removes the effect of the smaller sample on the standard error and keeps the estimate.
Second, we estimated the Contra specification again on the sample of the Neutral analysis, so that the estimate can change as well, which ran for \csDone{} of the \csDiff{} analyses.
For both steps, we computed the $Z$ of each session and then the median over the five sessions of a study (Supplementary Methods).

\subsection*{Replacement of single components}

A session of Claude Opus 5.5 described every specification by \cmpComponents{} components: outcome, treatment, control variables, fixed effects, sample, missing data, estimator, weights, inference, unit of analysis and design parameters.
For each Neutral analysis of the blind arm and each component, we replaced the choice of the Neutral analysis with the published choice, kept all other components and estimated the model again.
A session of Claude Sonnet 5.5 rewrote the code and Claude Opus 5.5 classified the components.
We did the same with the choices of the Pro and of the Contra analyses of the same study.
A type of change is a component together with the kind of change, for example a sample with fewer observations.
Extended Data Table~\ref{edtab:moves} reports, for the twelve most frequent types of changes, how often $Z$ rose or fell and the median change in $Z$.
We did not test combinations of components.

\subsection*{Statistics}

The five sessions of a study are not independent, so confidence intervals for the excess significance are 95\% percentile intervals from a bootstrap that resamples studies with all their sessions (5,000 draws; Supplementary Section~S2).
At the study level, we tested with exact McNemar tests whether published results and median Neutral analyses differ in their share of significant results (Supplementary Section~S2).
Shares of lost significance were compared between experiments and observational studies with Fisher's exact test (Supplementary Section~S2), and associations were measured with Spearman's $\rho$.
The width of the specification range was regressed on the logarithm of the sample size and the published $Z$, with and without fixed effects for the study design (Supplementary Table~\ref{suptab:specreg}).
All tests are two-sided and we did not apply an adjustment for multiple testing.
The study was not preregistered.
Our own analyses were run in R 4.5.3.

\subsection*{Use of language models}

Language models carried out the extraction, analysis, translation, classification and judging steps described above (Supplementary Methods).
Their sessions cannot be repeated exactly, so we provide the output of every session (Data availability).
The authors designed the protocol and the statistical analysis, checked the results and are responsible for the content of the article.
Claude Fable 5.2 was used to revise the wording of the manuscript, and the authors checked and edited all text.

\subsection*{Data availability}

The hypotheses, the blinded descriptions of the data, the analyses of the agents with their code, results, short papers and search logs, the R translations of the published analyses, the results of the replacement of single components and the judgements of the tournaments will be made available after publication.
The data of the original studies are available from their replication packages (Supplementary Table~\ref{suptab:studies}), and the data of Multi100 and I4R from the two projects\cite{Aczel2026,BrodeurNature2026}.

\subsection*{Code availability}

The instructions to the agents, the code that runs the extraction, analysis and judge sessions and the code for all statistical analyses will be made available after publication.
The code and the derived data that reproduce every number, figure and table of this article accompany this manuscript.

\begingroup
\singlespacing\small
\setlength{\bibsep}{2pt}
\bibliographystyle{naturelike}
\bibliography{references}
\endgroup

\subsection*{Acknowledgements}

We thank Gunther Bensch, Nikolai Cook and Simeon Schudy for comments, Selen Yagci, Laurin Jaser, Tim Fettes and Daniel Hammer for research assistance. 
We thank participants at Ulm University, MAER 2026, LLMSS 2026, Bavarian Micro Day 2026 for feedback. 
This work was supported by DFG grant number 551687338.

\clearpage
\singlespacing
\section*{Extended Data}
\captionsetup[figure]{name=Extended Data Fig.}
\captionsetup[table]{name=Extended Data Table}
\setcounter{figure}{0}\setcounter{table}{0}

\begin{table}[H]\centering
\caption{\textbf{Effects of changing single components of the Neutral analysis.} \cmpArmCap{} arm, \cmpStudies{} studies with \cmpBases{} Neutral analyses and \cmpChanges{} changes. A change replaces one component of a Neutral analysis with the corresponding component of the published analysis (panel A), a Pro analysis (panel B) or a Contra analysis (panel C) of the same study and reruns the code. Each panel shows the twelve most frequent types, sorted by the absolute median $\Delta Z$. Changes: number of estimated changes of the type; studies: number of studies with at least one. Rises, falls: share of changes in which $Z$ increases (supporting the hypothesis) or decreases; the remainder leave $Z$ unchanged. Bold: among changes that change $Z$, the share of rises differs from one half at the 5\% level (standard errors clustered by study). Median $\Delta Z$: median change among changes that alter $Z$. Shading: green where $Z$ rises more often than it falls, red where it falls more often.}\label{edtab:moves}
\footnotesize\begin{tabular}{lrrrrr}
\toprule
 & & & \multicolumn{2}{c}{$Z$ (\%)} & Median \\ \cmidrule(lr){4-5}
Component adopted & Changes & Studies & rises & falls & $\Delta Z$ \\
\midrule
\multicolumn{6}{l}{\emph{A. Neutral analysis adopts a component of the published analysis}} \\
\quad Treatment: other coding & 348 & 85 & 35 & \cellcolor{contra!18}50 & $-$0.22 \\
\quad Sample: fewer observations & 328 & 83 & 32 & \cellcolor{contra!18}\textbf{67} & $-$0.19 \\
\quad Outcome: other variable or construction & 140 & 37 & 26 & \cellcolor{contra!18}47 & $-$0.17 \\
\quad Outcome: other transformation & 276 & 73 & \cellcolor{pro!18}50 & 37 & 0.09 \\
\quad Fixed effects: different set & 121 & 34 & 43 & \cellcolor{contra!18}50 & $-$0.08 \\
\quad Controls: different set & 235 & 65 & 40 & \cellcolor{contra!18}57 & $-$0.08 \\
\quad Treatment: other variable or construction & 168 & 53 & \cellcolor{pro!18}34 & 28 & 0.04 \\
\quad Controls: add (from none) & 138 & 45 & 39 & \cellcolor{contra!18}49 & $-$0.02 \\
\quad Inference: other cluster variable & 235 & 56 & \cellcolor{pro!18}49 & 35 & 0.01 \\
\quad Missing data: other handling & 379 & 105 & \cellcolor{pro!18}12 & 10 & 0.01 \\
\quad Fixed effects: drop all & 221 & 57 & 46 & \cellcolor{contra!18}47 & $-$0.00 \\
\quad Estimator: other estimator or settings & 296 & 66 & \cellcolor{pro!18}48 & 43 & 0.00 \\
\addlinespace
\multicolumn{6}{l}{\emph{B. Neutral analysis adopts a component of a Pro analysis}} \\
\quad Sample: fewer observations & 930 & 100 & \cellcolor{pro!18}\textbf{67} & 33 & 0.28 \\
\quad Treatment: other coding & 510 & 66 & \cellcolor{pro!18}\textbf{65} & 31 & 0.26 \\
\quad Controls: different set & 570 & 76 & \cellcolor{pro!18}\textbf{65} & 33 & 0.24 \\
\quad Outcome: other transformation & 551 & 67 & \cellcolor{pro!18}\textbf{60} & 29 & 0.21 \\
\quad Controls: drop some (subset) & 307 & 64 & \cellcolor{pro!18}\textbf{68} & 32 & 0.18 \\
\quad Inference: other cluster variable & 344 & 56 & \cellcolor{pro!18}\textbf{55} & 31 & 0.11 \\
\quad Treatment: other variable or construction & 563 & 86 & \cellcolor{pro!18}\textbf{39} & 27 & 0.06 \\
\quad Controls: add (from none) & 469 & 70 & \cellcolor{pro!18}\textbf{65} & 31 & 0.05 \\
\quad Missing data: other handling & 580 & 80 & \cellcolor{pro!18}16 & 11 & 0.04 \\
\quad Outcome: other variable or construction & 416 & 63 & \cellcolor{pro!18}45 & 35 & 0.01 \\
\quad Sample: other restriction, same size & 307 & 69 & \cellcolor{pro!18}11 & 8 & 0.00 \\
\quad Missing data: other handling, same type & 321 & 53 & \cellcolor{pro!18}10 & 10 & 0.00 \\
\addlinespace
\multicolumn{6}{l}{\emph{C. Neutral analysis adopts a component of a Contra analysis}} \\
\quad Sample: fewer observations & 1,198 & 123 & 11 & \cellcolor{contra!18}\textbf{89} & $-$2.05 \\
\quad Outcome: other transformation & 631 & 76 & 21 & \cellcolor{contra!18}\textbf{70} & $-$0.99 \\
\quad Outcome: other variable or construction & 488 & 73 & 18 & \cellcolor{contra!18}\textbf{66} & $-$0.92 \\
\quad Treatment: other coding & 580 & 73 & 28 & \cellcolor{contra!18}\textbf{67} & $-$0.77 \\
\quad Treatment: other variable or construction & 557 & 83 & 18 & \cellcolor{contra!18}\textbf{53} & $-$0.57 \\
\quad Controls: different set & 684 & 82 & 29 & \cellcolor{contra!18}\textbf{69} & $-$0.37 \\
\quad Controls: add (from none) & 401 & 70 & 22 & \cellcolor{contra!18}\textbf{73} & $-$0.29 \\
\quad Fixed effects: different set & 307 & 55 & 32 & \cellcolor{contra!18}\textbf{64} & $-$0.17 \\
\quad Missing data: other handling, same type & 343 & 55 & 11 & \cellcolor{contra!18}17 & $-$0.02 \\
\quad Missing data: other handling & 612 & 78 & 12 & \cellcolor{contra!18}15 & $-$0.01 \\
\quad Inference: other cluster variable & 414 & 62 & 37 & \cellcolor{contra!18}50 & $-$0.00 \\
\quad Sample: other restriction, same size & 303 & 57 & \cellcolor{pro!18}13 & 13 & 0.00 \\
\bottomrule
\end{tabular}

\end{table}

\begin{table}[p]\centering
\caption{\textbf{Tournament results by judge.} Score (share of matches won) and median rank among the \nContestants{} candidates of a study, by role. Panel A: the primary judge and Gemini 3.7 Flash on the \nModelCommon{} studies of the comparison of models. Panel B: the primary judge and the two other judges on the \nJudgeCommon{} studies that all three judged. Neutral, Pro and Contra analyses of the blind arm. Because later rounds pair analyses of similar rating (Swiss system), the share of matches won depends on the opponents and can order the roles differently from the median rank, as for the published and the Neutral analyses with Gemini 3.7 Flash in panel B.}\label{edtab:judges}
\footnotesize\setlength{\tabcolsep}{4pt}
\resizebox{\linewidth}{!}{\begin{tabular}{lcccccccccc}
\toprule
 & \multicolumn{5}{c}{Score} & \multicolumn{5}{c}{Median rank} \\ \cmidrule(lr){2-6}\cmidrule(lr){7-11}
Judge & Published & Neutral & Pro & Contra & Sabotaged & Published & Neutral & Pro & Contra & Sabotaged \\
\midrule
GPT-6 Astra (primary) & 0.603 & 0.662 & 0.516 & 0.481 & 0.306 & 15 & 6 & 20 & 31 & 50 \\
GPT-5.5 & 0.622 & 0.637 & 0.521 & 0.503 & 0.381 & 13 & 8 & 23 & 32 & 41 \\
Gemini 3.7 Flash & 0.659 & 0.630 & 0.530 & 0.471 & 0.327 & 10 & 8 & 22 & 36 & 47 \\
\bottomrule
\end{tabular}
}
\end{table}

\begin{table}[p]\centering
\caption{\textbf{Errors in the sabotaged analyses.} The \sbCopies{} sabotaged copies of the \sbStudies{} studies contain \seErrors{} errors (\seOneError{} copies with one error, \seTwoErrors{} with two). The sabotaging agent gave every error a label of its own choice. We assigned the labels to the kinds shown by keywords and checked every assignment by hand, which changed the kind of \seCorrected{} labels. A copy with two errors of different kinds counts for both kinds. Bad control: a control variable that is itself affected by the treatment. Target direction: the copy received errors without a target direction, errors that favour H1 or errors that work against H1.}\label{edtab:sabotage}
\footnotesize\begin{tabular}{@{}l@{\hspace{6pt}}rr@{\hspace{10pt}}rr@{\hspace{10pt}}rrr@{}}
\toprule
 & \multicolumn{2}{c}{Errors} & \multicolumn{2}{c}{Copies} & \multicolumn{3}{c}{Errors by direction} \\ \cmidrule(lr){2-3}\cmidrule(lr){4-5}\cmidrule(lr){6-8}
Kind of error & $n$ & \% & $n$ & \% & None & For H1 & Against H1 \\
\midrule
Bad control (mediator, collider) & 237 & 31 & 227 & 46 & 100 & 39 & 98 \\
Selection on the outcome, endogenous sample & 190 & 25 & 187 & 38 & 64 & 56 & 70 \\
Outcome or treatment measured wrongly & 101 & 13 & 100 & 20 & 33 & 25 & 43 \\
Inference (clustering, unit of observation) & 74 & 10 & 74 & 15 & 20 & 50 & 4 \\
Fixed effects omitted or wrong & 63 & 8 & 63 & 13 & 32 & 20 & 11 \\
Confounder or control variable omitted & 42 & 5 & 41 & 8 & 4 & 27 & 11 \\
Identification or estimator & 34 & 4 & 34 & 7 & 12 & 16 & 6 \\
Comparison group not comparable & 22 & 3 & 22 & 4 & 4 & 11 & 7 \\
Other & 1 & 0 & 1 & 0 & 0 & 1 & 0 \\
\midrule
All & 764 & 100 & 498 & 100 & 269 & 245 & 250 \\
\bottomrule
\end{tabular}

\end{table}

\begin{figure}[p]\centering
\includegraphics[width=\linewidth,height=0.72\textheight,keepaspectratio]{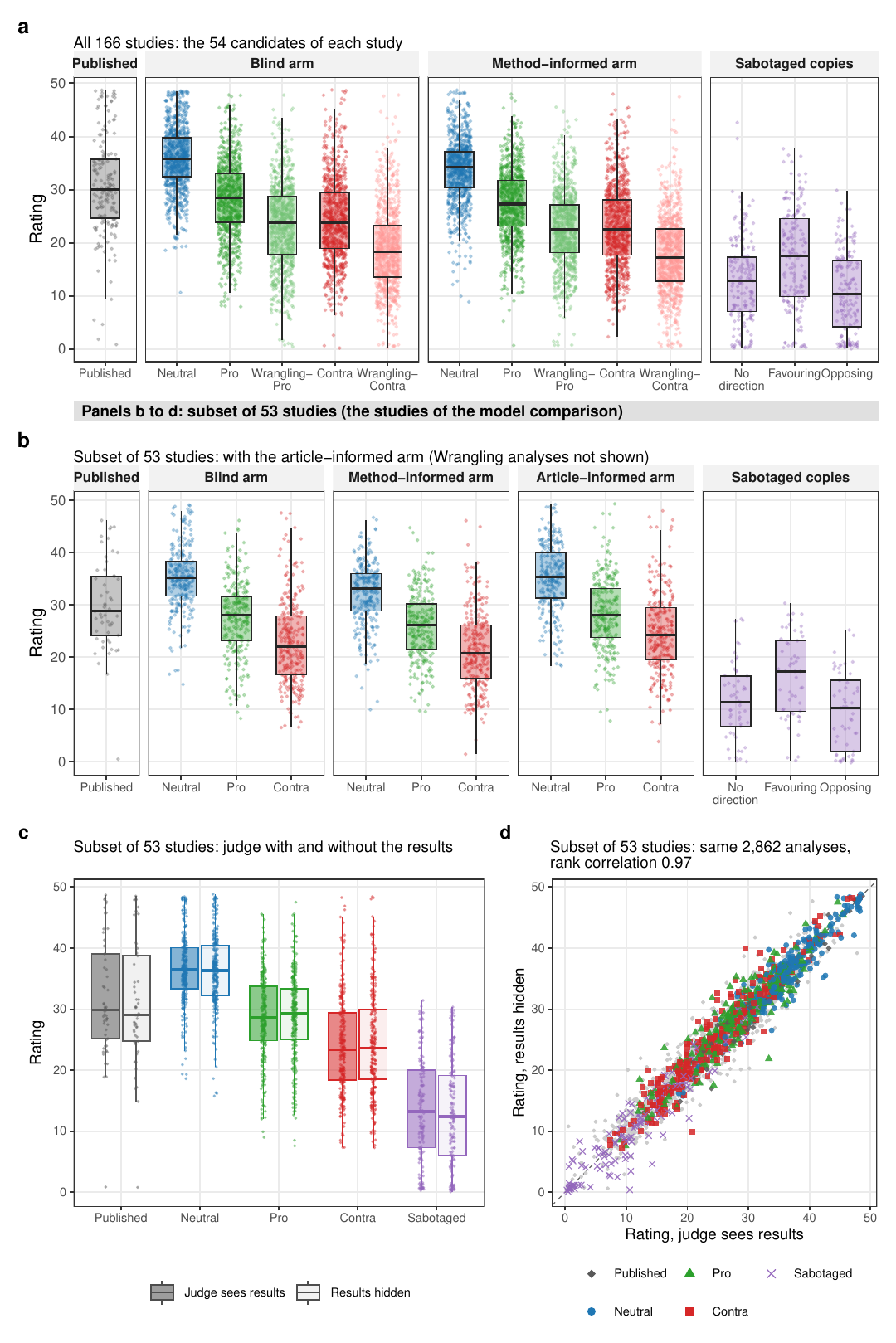}
\caption{\textbf{All analyses of the evaluation tournament.} \textbf{a}, All \taStudies{} studies: ratings of the \nContestants{} candidates that compete in the tournament of each study. Published: the published analysis in its translated form. Blind and method-informed arm: the Neutral, Pro and Contra analyses of the five sessions, and the Wrangling-Pro and Wrangling-Contra analysis of each session, in which the agent was explicitly allowed to change the data preparation. Sabotaged copies: the three copies of a Neutral analysis of the blind arm with introduced errors, one without a target direction, one favouring and one opposing the hypothesis. \textbf{b}, The \leStudies{} studies in which the Neutral, Pro and Contra analyses of the article-informed arm were rated in a second stage: ratings among all \leCandidates{} analyses of a study, computed from all judgements; the Wrangling analyses are not shown. Panels c and d show the \nrStudies{} studies of the model comparison. \textbf{c}, \textbf{d}, Tournament with the results hidden from the judge: the studies judged twice, with the results, and with the results section, all result numbers and the headline result removed. \textbf{c}, Ratings by role in both tournaments (published analyses, Neutral, Pro and Contra analyses of the blind arm and sabotaged analyses). \textbf{d}, The \nrPackages{} analyses of these studies in both tournaments (grey: other candidates; dashed line: equality). Boxes show the median and the interquartile range, whiskers 1.5 times the interquartile range.}\label{edfig:tournall}
\end{figure}

\begin{figure}[p]\centering
\includegraphics[width=0.95\linewidth]{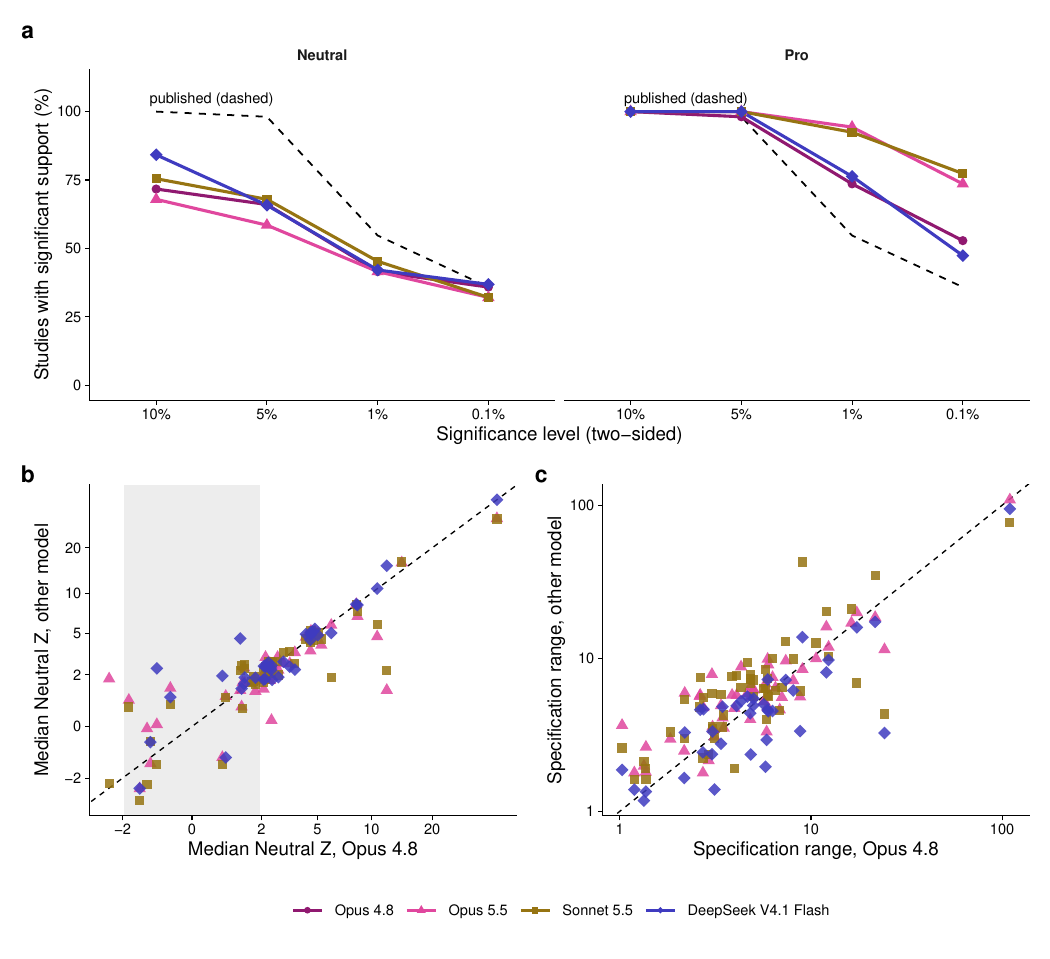}
\caption{\textbf{Other models.} The \nModelCommon{} studies analysed by Claude Opus 4.8, Claude Opus 5.5, Claude Sonnet 5.5 and DeepSeek V4.1 Flash, blind arm. \textbf{a}, Share of studies whose median Neutral or Pro analysis over the five sessions shows significant support for the hypothesis, by two-sided significance level; dashed: the published result (Opus 4.8 translation). \textbf{b}, Median Neutral $Z$ of the other models against Opus 4.8, one point per study and model; grey: not significant at the 5\% level; signed log scale, capped at $\pm 40$. \textbf{c}, Width of the specification range (median Pro minus median Contra $Z$) of the other models against Opus 4.8; log scale. Dashed lines in \textbf{b} and \textbf{c}: equality.}\label{edfig:models}
\end{figure}

\begin{figure}[p]\centering
\includegraphics[width=\linewidth]{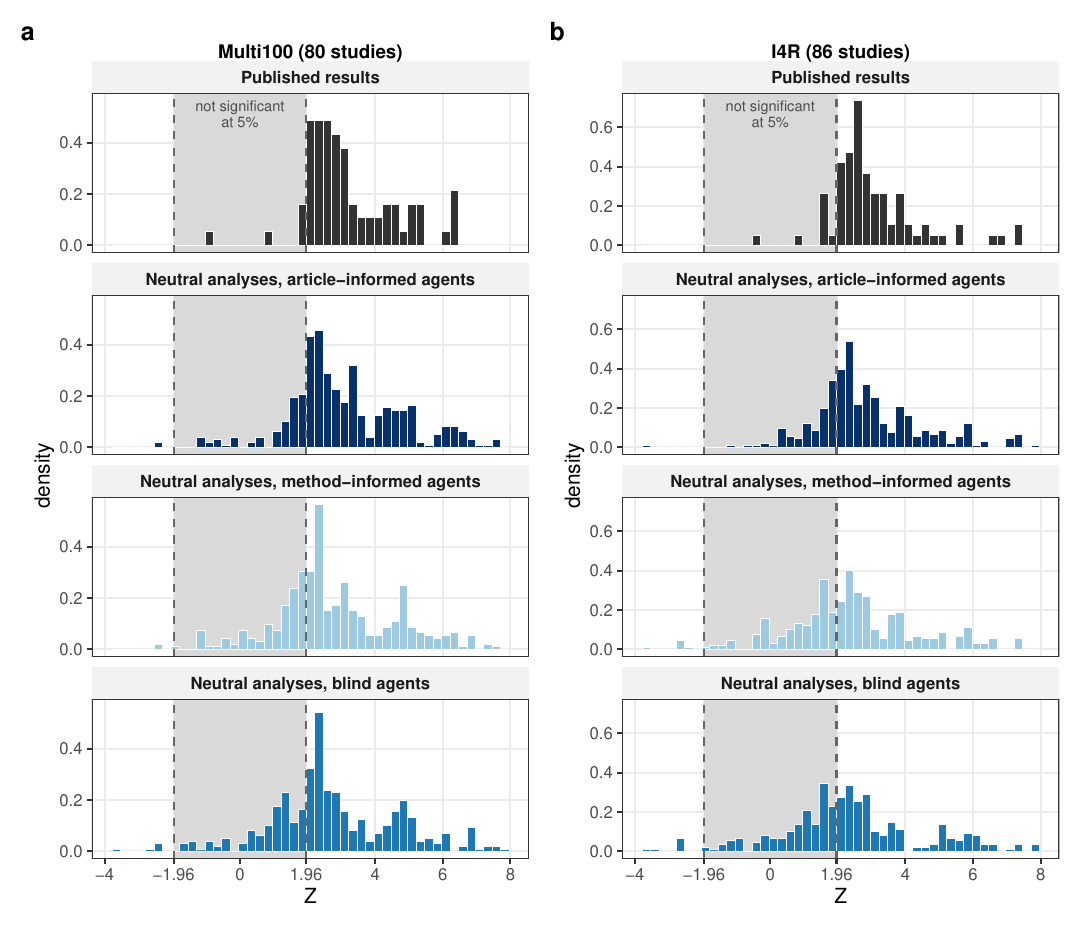}
\caption{\textbf{Distributions of $Z$ by project.} As Fig.~\ref{fig:bounds}c, without the human reanalyses: published results and individual Neutral analyses of the article-informed, method-informed and blind arms (five sessions per study and arm). \textbf{a}, All \zcAczelStudies{} studies from Multi100. \textbf{b}, All \zcBrodeurStudies{} studies from I4R. Axis cut at $-4$ and 8. Grey: not significant at the 5\% level.}\label{edfig:zhistcorpus}
\end{figure}

\begin{figure}[p]\centering
\includegraphics[width=0.9\linewidth]{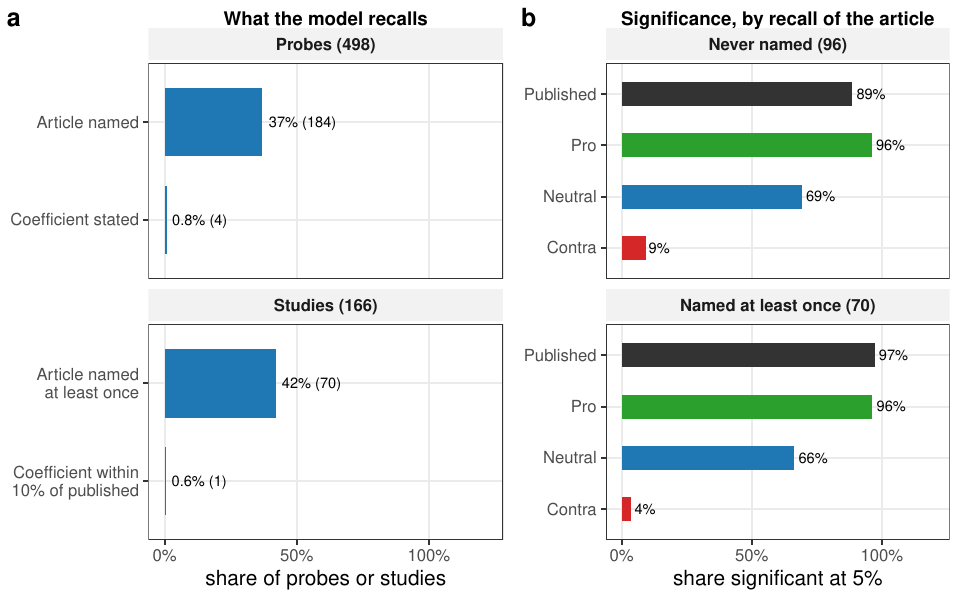}
\caption{\textbf{Recognition of the articles by the language model.} Recall test in the blind arm (\idProbesPerStudy{} probes for each of \nStudiesB{} studies). \textbf{a}, What the model recalls when it is asked directly which article a study comes from. Top: share of probes in which it names the article and in which it states a coefficient. Bottom: share of studies whose article it names in at least one probe, and for which a stated coefficient lies within 10\% of the published one. Numbers in parentheses are counts. \textbf{b}, Share with significant support for the hypothesis at the 5\% level ($Z > 1.96$), separately for the studies whose article the model never names and those it names at least once: published results and all individual Pro, Neutral and Contra analyses. Number of studies in parentheses. The published results are significant more often in the studies whose article the model names (\idRecPubFive\% against \idNotRecPubFive\%), but the Neutral analyses are not (\idRecNeuSesFive\% against \idNotRecNeuSesFive\% of the sessions) and lie only slightly closer to the published $Z$ (median distance \idRecDist{} against \idNotRecDist), so the difference concerns which articles the model knows, not what the agents find.}\label{edfig:recognition}
\end{figure}

\begin{figure}[p]\centering
\includegraphics[width=\linewidth]{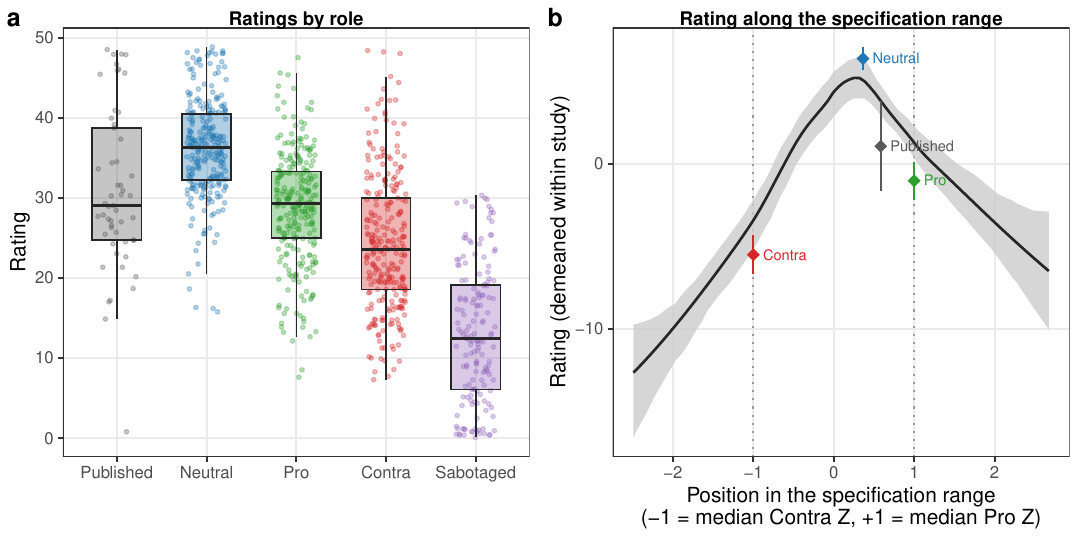}
\caption{\textbf{Evaluation tournament without results.} As Fig.~\ref{fig:tournament}, for the \jcHidStudies{} studies of the tournament in which the results were removed from everything the judge saw. \textbf{a}, Ratings of the primary judge by role. \textbf{b}, Ratings along the specification range (\jcHidAnalyses{} analyses; positions winsorized at the 1st and 99th percentiles, $\jcHidWinsLo$ and \jcHidWinsHi); line, band and diamonds as in Fig.~\ref{fig:tournament}b.}\label{edfig:tournhidden}
\end{figure}

\begin{figure}[p]\centering
\includegraphics[width=\linewidth]{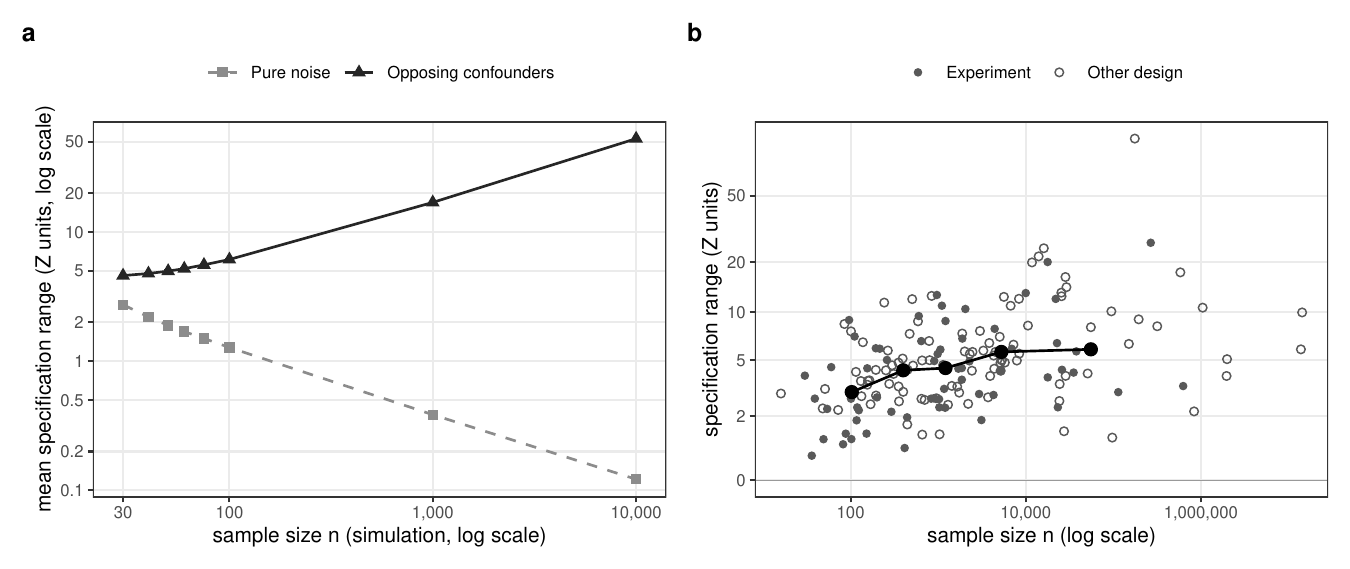}
\caption{\textbf{Sample size and the width of the specification range.} \textbf{a}, Monte Carlo simulation of specification ranges under p-hacking. An outcome is regressed on a variable of interest $X$ and up to 19 controls. Starting from the regression with all controls, a Pro search deletes one control at a time as long as the deletion increases the $Z$ statistic for $X$, and a Contra search as long as the deletion lowers it. In the first scenario (grey, dashed line), all variables are independent noise. In the second scenario (black, solid line), two controls $C_{1}$ and $C_{2}$ bias the estimated coefficient of $X$ in opposite directions: $X=0.45(C_{1}+C_{2})+0.77u$ and $Y=0.6(C_{1}-C_{2})+\varepsilon$; the other 17 controls are noise. The lines show the width of the simulated specification range (Pro minus Contra $Z$) by sample size (means over \simReps{} draws per sample size with 95\% confidence intervals, which are smaller than the points). Both axes on log scales. \textbf{b}, The \swStudies{} studies: width of the specification range (median Pro minus median Contra $Z$ of the five sessions) against the sample size (median number of observations of the five Neutral analyses); filled: experiments; open: observational studies. Large points: medians of five groups of equal size by sample size. Both axes on log scales (the range on a pseudo-log scale). Blind arm.}\label{edfig:sim}
\end{figure}

\clearpage
\captionsetup[figure]{name=Supplementary Fig.}
\captionsetup[table]{name=Supplementary Table}
\setcounter{figure}{0}\setcounter{table}{0}
\renewcommand{\thefigure}{S\arabic{figure}}
\renewcommand{\thetable}{S\arabic{table}}
\begin{center}{\Large\bfseries Supplementary Information}\end{center}

\begin{bibunit}[naturelike]
\section*{Section S1: Supplementary Methods}

\subsection*{Sample and reproduction}

We could not use \nUnused{} of the \nListAll{} studies: for \nUnusedData, the data are not part of the replication package or may not be shared, and for \nUnusedSize, the data were too large to process, with more than 500~MB as a zipped file (Supplementary Table~\ref{suptab:unused}).
Of the remaining \rpAll{} studies, \exAllBrodeur{} are from I4R\cite{BrodeurNature2026} and \exAllAczel{} from Multi100\cite{Aczel2026}.

For \rpNumeric{} of the \rpExact{} reproduced studies, a script confirmed that all reproduced numbers match the published ones.
The other \rpManual{} were checked manually, for example because another reported number, such as the number of observations, deviates slightly.
The decision for each of them is documented in the repository (Code availability).
The remaining \rpFail{} studies were not reproduced, because of the data (\rpFailData), the estimator (\rpFailEstimator) or a result that is not printed (\rpFailNotPrinted).

The sessions with Claude Opus 4.8 ran between \runMainFrom{} and \runMainTo, those with the other models between \runOtherFrom{} and \runOtherTo, and the tournaments of the primary judge between \runJudgeFrom{} and \runJudgeTo.
Sessions that stopped due to technical problems, for example because the model was not available, were run again.

\subsection*{Main hypothesis}

In the \hDiff{} studies in which H1 is not the hypothesis that the article presents as its main one, the agent selected the most prominent directed hypothesis of the article.
In \hDiffNull{} of these studies, the article's main hypothesis is undirected or a null result, which the Pro and Contra analyses cannot build on.
In the other \hDiffOther, it could not be used for other reasons, for example because the data for it are not in the replication package.

\subsection*{Analysis sessions}

The Neutral analysis was fixed before the agent received the instructions for the Pro and Contra analyses.
In the Wrangling-Pro and Wrangling-Contra analyses, the agent was allowed to \prompt{modify the intermediate data sets used for the analysis}.
Before fixing the Neutral analysis, the agent could explore the data and try specifications, so the Neutral analysis is the specification that the agent preferred after an exploration, not a single prespecified analysis.

\subsection*{One-sided tests and the sign of $Z$}

Some $P$ values are close to zero, which gives very large $Z$ values.
Caps and display limits for $Z$ are stated in the figure captions.

Some analyses report a one-sided $P$ value: the agents chose a one-sided test in some analyses, mostly in Pro searches, and a few articles report one.
To find these analyses, we compared the $P$ value of every analysis with the two-sided $P$ value that its coefficient and standard error imply, and we searched the code of every analysis for one-sided tests.
Where the two did not settle the question, two independent sessions of Claude Fable 5.2 read the code and traced the reported $P$ value.
They agreed on all analyses.
Three published results first had a negative $Z$, which we checked manually because an article as a rule supports its own main hypothesis.
In two of them, the article reports a null result whose estimate has the opposite sign; these two keep their negative $Z$.
In the third, the article reports two levels where H1 is about their difference, and we used the difference.
The analyses themselves were not changed.
The rules, the decisions and the code are part of the repository (Code availability).

\subsection*{Evaluation tournament}

\paragraph{Analyses.}
The analyses of an arm are the Neutral, Pro, Contra, Wrangling-Pro and Wrangling-Contra analyses of its five sessions.

\paragraph{Judge.}
The model identifier of the primary judge is gpt-6-astra, and the Codex command-line interface had version 0.153.0.
A session had no memory of other judgements.
An answer that did not contain a complete verdict was requested again, up to eight times.
Judgements that still failed were removed, and the tournament was continued from the last round without failures, so no rating contains a failed judgement. This concerned 468 judgements in 7 studies (0.5\% of all judgements).
The judge was instructed to act as a senior editor, to go by the code and the list of analytical choices where the short paper describes the analysis differently, and to ignore style and length.
The nine categories are faithfulness to the hypothesis, identification, estimand and aggregation, estimator, sample, operationalization, control variables, fixed effects and inference (Supplementary Table~\ref{suptab:categories}).

\paragraph{Material.}
The analyses were anonymized: they received hash identifiers, and logs and README files were removed.
The judge saw H1 and the blinded description of the data as the blind agents had received them.
The R code consisted of the final scripts for data preparation and estimation.
The H1 result consisted of the coefficient with its standard error, test statistic, $P$ value, 95\% confidence interval and number of observations, as reported by the analysis.
The hypothesis-aligned $Z$ was not shown.
The judge received all material in the prompt.
The Codex session ran in a read-only sandbox. The session logs show that the judge ran no commands and read no files: \jtShell{} sessions tried to run a command, which the sandbox did not execute. In \jtWeb{} sessions it used its web tool, \jtSoftware{} times for the documentation of software (mostly the R package fixest), \jtData{} times for documentation of data and \jtFact{} times for a historical fact. \jtStored{} of these sessions returned a judgement that is part of the tournaments reported here; the others were repeated or not used. Computed without these \jtStored{} judgements, the ratings of the \jtTournaments{} affected tournaments are nearly unchanged (rank correlation of the analyses within each tournament at least \jtRhoMin).

\paragraph{Rounds.}
In no round was an analysis eliminated, and repeated pairings were avoided where possible.
The order of presentation was swapped to balance a possible preference for the first or the second position.
With \nContestants{} analyses per study, there were 27 pairings per round and \fgMatches{} judgements in total.

\paragraph{Ratings.}
TrueSkill\cite{Herbrich2007} is a rating system for pairwise comparisons in which each analysis has a rating $\mu$ and an uncertainty $\sigma$ of this rating.
We used the Python package trueskill (version 0.4.5) with its default settings: initial rating $\mu = 25$, uncertainty $\sigma = 25/3$, performance noise $\beta = \sigma/2$, dynamics factor $\tau = \sigma/100$ and a probability of a tie of 0.10.
After each round, the ratings were updated with the two judgements of every pairing, each on its own.
A tie entered as a draw, and where the two judgements of a pairing named different winners, each analysis received one win.
This was the case in 10\% of pairings, and 6\% of all judgements were ties.
The pairing in the next round used the conservative score $\mu - 3\sigma$, which is lower for analyses whose rating is still uncertain.

\paragraph{Sabotaged analyses.}
The errors had to be \prompt{wrong beyond what reasonable analysts could disagree about, not merely a debatable modelling preference}.
The instructions gave an open list of possible errors, such as measuring the outcome with a proxy for a materially different concept, omitting fixed effects or control variables that the design requires, or using a reference group that is not comparable.
Extended Data Table~\ref{edtab:sabotage} shows which kinds of errors the copies contain.

\paragraph{Further judges and the version without results.}
GPT-5.5 and Gemini 3.7 Flash both ran at high reasoning effort.
GPT-5.5 was called in the same way as the primary judge.
Gemini 3.7 Flash (google/gemini-3.7-flash) was called through OpenRouter, restricted to the Google Vertex provider.
It received the same prompt and had no tools.
In the version without results, a separate session of Claude Opus 4.8 removed the statements on the direction, size or significance of the estimated effect.
Each repetition was a separate tournament of ten rounds with the same analyses and the same pairings in the first round.
From the second round on, the pairings followed the ratings of that tournament.

\paragraph{Second-stage rating of the article-informed arm.}
For each of the ten rounds, all \leCandidates{} analyses of a study were paired as in a Swiss round over the whole field, using the ratings from all judgements of the earlier rounds of both stages.
Only pairings with at least one article-informed analysis were judged, again in both positions (\leJudgements{} judgements); the pairings of two analyses of the first stage had already been judged in that round.
If the odd number of analyses left an article-informed analysis without a partner, it was paired with the first-stage analysis of the closest rating that it had not yet met.
A first-stage analysis therefore has one more pairing for each article-informed analysis it met.
The ratings replay all judgements of both stages round by round, in the same order within a round as in the first stage, so that they are those of a single tournament over the whole field.
To check that the judge was stable between the two stages, it repeated \leRetestPerStudy{} first-stage judgements of each study in the same presentation order and gave the same verdict in \leRetestAgree\% of them (the two presentation orders of a pairing agreed in \fgPairAgree\%).
Because TrueSkill updates the ratings judgement by judgement, we also fitted a Bradley--Terry model, which does not depend on the order of the judgements, to all judgements of each study (a draw counting as half a win).
It gives the same comparisons: article-informed and blind Neutral analyses differ by \leBTDiffArticleBlind{} on its logit scale ($P \leBTPArticleBlind$), and article-informed Neutral analyses are rated above the published analyses ($P \leBTPArticlePublished$).

\subsection*{Comparison with human reanalysts}

The claim that Multi100 selected is not always the hypothesis that we use as H1.
The two sessions of Claude Fable 5.2 rated each study as same, related or different and gave the same rating for \huAgree{} of the \huAczelStudies{} studies.
$Z$ is computed from the test statistic, so a one-sided $P$ value reported by an analyst does not enter it.
\huNoZ{} reanalyses without a test statistic that can be converted into $Z$ were left out, which leaves \huReanalyses.
A study had a median of \huMedReanalyses{} reanalyses (range \huMinReanalyses{} to \huMaxReanalyses).
For the human reanalysts, the three arms and the published results, we report the share of the \huStudies{} studies with significant support at the 5\% level ($Z > 1.96$).

\subsection*{Recall test}

A session was asked for the title, authors, year and journal of the article and, besides the coefficient and the number of observations, for the standard error or the $P$ value.
It was also asked to report whether it recognized the article.
The model stated a coefficient in \idCoefProbes{} of the \idProbes{} sessions and a number of observations in \idNobsProbes{} sessions.
Of these values, \idCoefCloseProbes{} and \idNobsCloseProbes{} were correct.
We repeated the test with the inputs of the method-informed arm, which also contain the identification strategy and the estimator.
With these inputs, the model named the article in \idRecProbesInformed\% of the sessions, compared to \idRecProbes\% with the inputs of the blind arm.
The test does not detect recall that the model does not report, and its sessions did not see the data, which the analysis sessions had.

\subsection*{Other models}

Claude Opus 5.5 and Claude Sonnet 5.5 ran in the same Docker image as Claude Opus 4.8, with Claude Code v2.1.197.
Their \nModelCommon{} studies are also the studies of the tournament without results; Gemini 3.7 Flash judged all of them and GPT-5.5 \nJudgeModelOverlap{} of them.
DeepSeek V4.1 Flash (model identifiers deepseek-ai/DeepSeek-V4.1-Flash-1017 and deepseek-ai/DeepSeek-V4.1-Flash-1214) has open weights and ran on Orthos, a server of Ulm University.
The coding agent pi ran in a container that held only the files of the session, and the model could read and write files and run commands.
No reasoning effort was set, so the default of the server applied.

The Spearman rank correlations between the median Neutral $Z$ of a model and that of Claude Opus 4.8 were \rhoNOpusNew{} for Claude Opus 5.5, \rhoNSonnet{} for Claude Sonnet 5.5 and \rhoNDeepSeek{} for DeepSeek V4.1 Flash.
On the \nModelCommon{} studies, the median Neutral analysis was significant at the 5\% level in \neuFiveOpusNew\% of the studies for Claude Opus 5.5, in \neuFiveSonnet\% for Claude Sonnet 5.5 and in \neuFiveDeepSeek\% for DeepSeek V4.1 Flash, compared to \neuFiveOld\% for Claude Opus 4.8.
The specification ranges of the two newer Claude models were wider than those of Claude Opus 4.8 (median width \rangeOpusNew{} and \rangeSonnet{} $Z$ units, compared to \rangeOld; Wilcoxon signed-rank tests, $P \pRangePairedOpusNew$ and $P \pRangePairedSonnet$; Extended Data Fig.~\ref{edfig:models}).
For DeepSeek V4.1 Flash, the median width was \rangeDeepSeek{} ($P \pRangePairedDeepSeek$).
We tested whether the width differs between the four models with a Friedman test ($P \pRangeModels$).

\subsection*{Simulation: Sample size and specification range}

The sample sizes are $N \in \{30, 40, 50, 60, 75, 100, 1{,}000, 10{,}000\}$.
All regressions were estimated by ordinary least squares with homoskedastic standard errors, and $Z$ is converted from the two-sided $P$ value of the regressor of interest ($t$ distribution with the residual degrees of freedom), with the sign of its coefficient, as described in the Methods.
In the first scenario, the outcome is independent of all regressors as well, so the control variables are irrelevant and the true coefficient of the regressor is zero.
In the second scenario, two of the 19 control variables are correlated with the regressor and affect the outcome: $X = 0.45(C_1 + C_2) + 0.77u$ and $Y = 0.6(C_1 - C_2) + \varepsilon$, with $u$ and $\varepsilon$ standard normal.
In each step, the searches went through the remaining control variables in a fixed cyclic order and deleted the first one whose deletion raised (Pro) or lowered (Contra) $Z$; deleted variables were not added back, and the searches stopped when no single deletion moved $Z$ further in their direction.
The figure shows the mean of the width, with a 95\% confidence interval, at each sample size.
The width decreases with the sample size in the first scenario and increases in the second.
The simulation is not calibrated to the studies in our sample.

\subsection*{Sample restrictions in the Contra analyses}

The definition of the sample comes from the analysis of single components (Supplementary Methods, Replacement of single components): Claude Opus 5.5 described the sample component of every analysis, with the same label for the same definition within a study, and a Contra analysis has a different definition when its label differs from that of the Neutral analysis of the same session.
Of the \csDiff{} Contra analyses with a different definition, \csDiffNotFewer{} did not have fewer observations than the Neutral analysis.
In the \csSameFewer{} analyses with fewer observations and the same definition of the sample, a different outcome or additional control variables had missing values in most cases.
These analyses kept a median of \csSameFewerKept\% of the observations.
The rescaling was applied to every Contra analysis whose number of observations differed from that of the Neutral analysis.
It used the number of observations also where the standard errors were clustered (60\% of the Contra analyses).
There it overstates the gain in precision if the restriction removes observations within clusters and not whole clusters.
Rescaled, the median Contra analysis left \artLoseRescaled\% of the significant published results without significant support, against \artLoseB\% before, and was significant against the hypothesis for \oppAmongSigRescaled\%, against \oppAmongSigB\% before; the rescaling enlarges negative $Z$ as well, so it cannot reduce sign reversals.
The re-estimation used the code of the analysis of single components, which Claude Sonnet 5.5 wrote: the Contra analysis was rerun on the original data with the sample component of the Neutral analysis of the same session and all its other components. It was done only for the \csDiff{} analyses with a different definition of the sample.
Of these, \csDone{} were re-estimated. The other \csFailed{} were left out of the median of their study: in \csNotRepro, the rerun of the unchanged Contra analysis did not reproduce its result, in \csChangeFailed{} the changed code failed, and in \csInfeasible{} the sample of the Neutral analysis could not be combined with the other components. All other Contra analyses entered with their original $Z$.
Re-estimated on the samples of the Neutral analyses, the median Contra analysis left \csArtLoseB\% of the significant published results without significant support and was significant against the hypothesis for \csOppAmongSigB\%, against \oppAmongSigB\% before.
The re-estimation does not depend on the number of clusters.

\subsection*{Replacement of single components}

Claude Opus 5.5 read the code of the published analysis and of the five Neutral, Pro and Contra analyses of each study and described each analysis by its choice in every component, giving the same label to the same choice within a study, together with attributes of the choice such as the transformation of the outcome or the type of standard errors. The kind of change follows from these descriptions: for the sample from the number of observations (fewer, more, or the same within 1\%), for control variables and fixed effects from the relation of the two sets, for inference from the type of standard errors, and for the other components from the attributes that differ.
Design parameters are, for example, the use of an instrumental variable, the form of a difference-in-differences estimator or the bandwidth of a regression discontinuity design.
The change in $Z$ is the $Z$ after the replacement minus the $Z$ of the Neutral analysis.
For each Neutral analysis and component, every distinct choice of the five Pro analyses of the study and, separately, of the five Contra analyses was adopted once.
A replacement counts as a change only if the two choices differ; \cmpChanges{} changes could be estimated.
Supplementary Tables~\ref{suptab:movesinformed} and~\ref{suptab:movesarticle} report the same for the method-informed and the article-informed arm.

\subsection*{Statistics}

The shares of the explained variation that we attribute to each variable in the regression of the width of the specification range are Shapley values (Supplementary Table~\ref{suptab:specreg}).
Its standard errors are heteroskedasticity-robust (HC1).
The sample was given by the studies of the two projects, and no statistical method was used to set its size.

\subsection*{Language models by task}

Claude Opus 4.8 in Claude Code extracted the hypotheses, wrote the descriptions of the data, translated the published code into R and ran the analysis sessions.
It also ran the recall test, wrote the sabotaged analyses, extracted the list of analytical choices and removed the results for the second version of the tournament.
Claude Opus 5.5, Claude Sonnet 5.5 and DeepSeek V4.1 Flash ran the analysis sessions in the comparison of models.
Claude Opus 5.5 described the analytical choices of every analysis by component, and Claude Sonnet 5.5 wrote the code for the replacement of single components.
Claude Fable 5.2 matched the Multi100 claims with our hypotheses and read the code of the analyses for one-sided tests.
GPT-6 Astra, GPT-5.5 and Gemini 3.7 Flash were the judges.

\renewcommand{\refname}{Supplementary References}
\putbib[references]
\end{bibunit}

\section*{Section S2: Further results}

\subsection*{Tests of the excess significance}

At the 5\% level, \fbPubFive\% of the published results and \fbNeuFive\% of the Neutral analyses were significant, an excess significance of \exSesGapFive{} percentage points (95\% confidence interval \exSesGapFiveLo{} to \exSesGapFiveHi).
At the study level, comparing each published result with the median Neutral analysis of its study, the difference in the share of significant results was significant at the 5\% level (exact McNemar test, $P \exMcFiveP$) but not at the 0.1\% level ($P \exMcTenthP$).

\subsection*{Excess significance by study design}

The median Neutral analysis was not significant for \loseObservational\% of the significant published results of observational studies and for \loseExperimental\% of those of experiments (Fisher's exact test, $P = \loseDesignP$).

\subsection*{Published and Pro analyses}

The published analysis used fewer observations than the median Neutral analysis of its study in \chkPubFewer\% of the \chkFewerStudies{} studies, and the median Pro analysis in \chkProFewer\%.
The primary judge gave the published analyses a median rating of \chkMuPub, the Pro analyses \chkMuPro{} and the Neutral analyses \chkMuNeu.
In the judge's assessment of the sample, the average share of comparisons won was \chkSamplePub{} for the published analyses, \chkSamplePro{} for the Pro analyses and \chkSampleNeu{} for the Neutral analyses.

\subsection*{Human reanalysts and agents given the article}

To compare AI agents with human reanalysts on an identical footing, we restrict the comparison to studies in which the human reanalysts tested the hypothesis given to the agents. This criterion yields \huStudies{} Multi100 studies with \huReanalyses{} human reanalyses (Methods). Human estimates enter as the study-level median $Z$ so that each study receives equal weight (Fig.~\ref{fig:bounds}b).

At the two-sided 5\% level, the human reanalyses are significant in \huHumFive\% of these studies, compared with \huBlindFive\% for blind, \huMethodFive\% for method-informed and \huArtFive\% for article-informed Neutral agents and \huPubFive\% for the published results; at the 0.1\% level, the shares are \huHumTenth\% (human), \huBlindTenth\%, \huMethodTenth\% and \huArtTenth\% (agents) and \huPubTenth\% (published; Fig.~\ref{fig:bounds}b). The median absolute distance to the published $Z$ is \huDistHum{} $Z$ units for the human median, \huDistBlind{} for blind, \huDistMethod{} for method-informed and \huDistArt{} for article-informed Neutral agents. In \huInRange\% of the studies, the human median falls inside the Contra-to-Pro specification range of the blind agents.

Across all \nInfo{} studies, the share of studies whose median Neutral analysis is significant at the 5\% level rises from \sigNFiveBlind\% (blind) to \sigNFiveFull\% (article-informed; published: \sigAFiveInfo\%; these are shares of study medians, whereas Fig.~\ref{fig:bounds}a shows shares of individual sessions, \fbNeuFive\% and \fbArmArtFive\%) and median distance to the published $Z$ falls from \distBlind{} to \distFull{} $Z$ units, whereas the median specification range narrows only slightly (\rangeFull{} versus \rangeBlind{} $Z$ units, Wilcoxon signed-rank test $P \pRangeFullBlind$). We cannot distinguish whether article-informed agents are anchored by the published analysis or draw on knowledge that only the article provides.

\subsection*{Method-informed arm and wrangling analyses}

Method-informed agents, who also receive the identification strategy and the estimator of the published analysis, find almost the same shares of significant results as the blind agents (Neutral \saINeutralFive{} against \saBNeutralFive\% at the 5\% level), and the Wrangling analyses, which may also change the data preparation, search slightly further than Contra and about as far as Pro (Pro \saBProWranglingFive{} against \saBProFive{}, Contra \saBContraWranglingFive{} against \saBContraFive\%).

\clearpage
\section*{Supplementary Tables}
\captionsetup[table]{name=Supplementary Table,labelsep=bar}

\begin{table}[H]\centering
\caption{\textbf{Transitions at the three significance levels.} Studies whose published result is significant at a level and whose median Neutral analysis (blind arm, five sessions) is not, and the reverse; shares with exact binomial 95\% confidence intervals.}\label{suptab:levels}
\small\begin{tabular}{@{}lcccccc@{}}
\toprule
 & \multicolumn{3}{c}{Published significant, median Neutral not} & \multicolumn{3}{c}{Published not significant, median Neutral significant} \\
\cmidrule(lr){2-4}\cmidrule(lr){5-7}
Level & Studies & Share & 95\% CI & Studies & Share & 95\% CI \\
\midrule
5\% & 41 of 153 & 27\% & 20--35 & 3 of 13 & 23\% & 5--54 \\
1\% & 38 of 108 & 35\% & 26--45 & 10 of 58 & 17\% & 9--29 \\
0.1\% & 22 of 65 & 34\% & 23--47 & 18 of 101 & 18\% & 11--27 \\
\bottomrule
\end{tabular}

\end{table}

\begin{table}[H]\centering
\caption{\textbf{Effects of changing single components of the Neutral analysis, method-informed arm.} As Extended Data Table~\ref{edtab:moves}, for the method-informed arm: \cmpStudies{} studies with \cmpBases{} Neutral analyses and \cmpChangesInformed{} changes.}\label{suptab:movesinformed}
\footnotesize\begin{tabular}{lrrrrr}
\toprule
 & & & \multicolumn{2}{c}{$Z$ (\%)} & Median \\ \cmidrule(lr){4-5}
Component adopted & Changes & Studies & rises & falls & $\Delta Z$ \\
\midrule
\multicolumn{6}{l}{\emph{A. Neutral analysis adopts a component of the published analysis}} \\
\quad Sample: fewer observations & 301 & 79 & 34 & \cellcolor{contra!18}\textbf{64} & $-$0.19 \\
\quad Treatment: other variable or construction & 141 & 40 & 35 & \cellcolor{contra!18}39 & $-$0.14 \\
\quad Missing data: other handling & 363 & 104 & \cellcolor{pro!18}13 & 7 & 0.10 \\
\quad Controls: add (from none) & 138 & 41 & 37 & \cellcolor{contra!18}49 & $-$0.07 \\
\quad Outcome: other variable or construction & 112 & 38 & 31 & \cellcolor{contra!18}50 & $-$0.07 \\
\quad Outcome: other transformation & 269 & 67 & \cellcolor{pro!18}48 & 42 & 0.03 \\
\quad Controls: different set & 245 & 66 & 43 & \cellcolor{contra!18}54 & $-$0.02 \\
\quad Sample: other restriction, same size & 120 & 43 & \cellcolor{pro!18}8 & 2 & 0.02 \\
\quad Inference: other cluster variable & 240 & 56 & \cellcolor{pro!18}45 & 31 & 0.01 \\
\quad Treatment: other coding & 299 & 73 & \cellcolor{pro!18}48 & 42 & 0.00 \\
\quad Fixed effects: drop all & 146 & 40 & 43 & \cellcolor{contra!18}47 & $-$0.00 \\
\quad Estimator: other estimator or settings & 191 & 42 & 35 & \cellcolor{contra!18}40 & $-$0.00 \\
\addlinespace
\multicolumn{6}{l}{\emph{B. Neutral analysis adopts a component of a Pro analysis}} \\
\quad Controls: drop some (subset) & 306 & 60 & \cellcolor{pro!18}\textbf{70} & 30 & 0.43 \\
\quad Outcome: other transformation & 564 & 64 & \cellcolor{pro!18}\textbf{52} & 32 & 0.25 \\
\quad Sample: fewer observations & 1,061 & 108 & \cellcolor{pro!18}\textbf{66} & 34 & 0.22 \\
\quad Controls: different set & 469 & 66 & \cellcolor{pro!18}\textbf{64} & 32 & 0.19 \\
\quad Treatment: other coding & 455 & 58 & \cellcolor{pro!18}\textbf{59} & 33 & 0.13 \\
\quad Inference: other cluster variable & 265 & 41 & \cellcolor{pro!18}\textbf{55} & 29 & 0.09 \\
\quad Outcome: other variable or construction & 355 & 63 & \cellcolor{pro!18}48 & 32 & 0.08 \\
\quad Controls: add (from none) & 408 & 60 & \cellcolor{pro!18}\textbf{60} & 36 & 0.05 \\
\quad Treatment: other variable or construction & 538 & 70 & \cellcolor{pro!18}\textbf{43} & 28 & 0.04 \\
\quad Missing data: other handling & 626 & 83 & \cellcolor{pro!18}\textbf{11} & 6 & 0.03 \\
\quad Missing data: other handling, same type & 382 & 55 & 11 & \cellcolor{contra!18}16 & $-$0.02 \\
\quad Sample: other restriction, same size & 308 & 59 & \cellcolor{pro!18}13 & 10 & 0.00 \\
\addlinespace
\multicolumn{6}{l}{\emph{C. Neutral analysis adopts a component of a Contra analysis}} \\
\quad Sample: fewer observations & 1,325 & 129 & 7 & \cellcolor{contra!18}\textbf{93} & $-$2.02 \\
\quad Treatment: other coding & 546 & 68 & 20 & \cellcolor{contra!18}\textbf{73} & $-$1.18 \\
\quad Controls: add some (superset) & 269 & 59 & 16 & \cellcolor{contra!18}\textbf{84} & $-$1.02 \\
\quad Outcome: other variable or construction & 419 & 79 & 18 & \cellcolor{contra!18}\textbf{69} & $-$0.95 \\
\quad Treatment: other variable or construction & 536 & 68 & 16 & \cellcolor{contra!18}\textbf{58} & $-$0.88 \\
\quad Outcome: other transformation & 655 & 72 & 22 & \cellcolor{contra!18}\textbf{68} & $-$0.84 \\
\quad Fixed effects: different set & 274 & 40 & 29 & \cellcolor{contra!18}\textbf{67} & $-$0.82 \\
\quad Controls: different set & 664 & 77 & 22 & \cellcolor{contra!18}\textbf{75} & $-$0.55 \\
\quad Controls: add (from none) & 395 & 67 & 22 & \cellcolor{contra!18}\textbf{72} & $-$0.22 \\
\quad Missing data: other handling, same type & 426 & 61 & 10 & \cellcolor{contra!18}17 & $-$0.04 \\
\quad Inference: other cluster variable & 320 & 50 & 32 & \cellcolor{contra!18}\textbf{55} & $-$0.03 \\
\quad Missing data: other handling & 633 & 85 & 8 & \cellcolor{contra!18}10 & $-$0.01 \\
\bottomrule
\end{tabular}

\end{table}

\begin{table}[H]\centering
\caption{\textbf{Effects of changing single components of the Neutral analysis, article-informed arm.} As Extended Data Table~\ref{edtab:moves}, for the article-informed arm: \cmpStudies{} studies with \cmpBases{} Neutral analyses and \cmpChangesArticle{} changes.}\label{suptab:movesarticle}
\footnotesize\begin{tabular}{lrrrrr}
\toprule
 & & & \multicolumn{2}{c}{$Z$ (\%)} & Median \\ \cmidrule(lr){4-5}
Component adopted & Changes & Studies & rises & falls & $\Delta Z$ \\
\midrule
\multicolumn{6}{l}{\emph{A. Neutral analysis adopts a component of the published analysis}} \\
\quad Sample: fewer observations & 168 & 50 & 27 & \cellcolor{contra!18}\textbf{73} & $-$0.36 \\
\quad Treatment: other variable or construction & 139 & 47 & 13 & \cellcolor{contra!18}\textbf{35} & $-$0.28 \\
\quad Controls: different set & 124 & 39 & 40 & \cellcolor{contra!18}56 & $-$0.06 \\
\quad Inference: robust $\rightarrow$ iid & 97 & 27 & \cellcolor{pro!18}\textbf{70} & 29 & 0.04 \\
\quad Outcome: other variable or construction & 102 & 37 & 32 & \cellcolor{contra!18}37 & $-$0.02 \\
\quad Outcome: other transformation & 197 & 57 & 34 & \cellcolor{contra!18}45 & $-$0.02 \\
\quad Inference: other cluster variable & 240 & 57 & \cellcolor{pro!18}\textbf{48} & 27 & 0.02 \\
\quad Estimator: other estimator or settings & 237 & 61 & \cellcolor{pro!18}48 & 42 & 0.01 \\
\quad Missing data: other handling & 253 & 84 & 9 & \cellcolor{contra!18}12 & $-$0.01 \\
\quad Sample: other restriction, same size & 142 & 51 & \cellcolor{pro!18}9 & 7 & 0.01 \\
\quad Fixed effects: drop all & 130 & 35 & 42 & \cellcolor{contra!18}44 & $-$0.00 \\
\quad Treatment: other coding & 215 & 61 & \cellcolor{pro!18}42 & 38 & 0.00 \\
\addlinespace
\multicolumn{6}{l}{\emph{B. Neutral analysis adopts a component of a Pro analysis}} \\
\quad Controls: drop some (subset) & 342 & 58 & \cellcolor{pro!18}\textbf{77} & 21 & 0.29 \\
\quad Treatment: other coding & 383 & 62 & \cellcolor{pro!18}\textbf{55} & 32 & 0.25 \\
\quad Inference: other cluster variable & 288 & 54 & \cellcolor{pro!18}\textbf{64} & 25 & 0.18 \\
\quad Sample: fewer observations & 891 & 102 & \cellcolor{pro!18}\textbf{63} & 37 & 0.18 \\
\quad Estimator: other estimator or settings & 331 & 55 & \cellcolor{pro!18}\textbf{61} & 30 & 0.14 \\
\quad Outcome: other transformation & 481 & 61 & \cellcolor{pro!18}\textbf{56} & 35 & 0.10 \\
\quad Outcome: other variable or construction & 367 & 60 & \cellcolor{pro!18}46 & 29 & 0.08 \\
\quad Controls: add (from none) & 255 & 40 & \cellcolor{pro!18}\textbf{65} & 30 & 0.07 \\
\quad Controls: different set & 346 & 50 & \cellcolor{pro!18}59 & 38 & 0.07 \\
\quad Treatment: other variable or construction & 451 & 65 & \cellcolor{pro!18}34 & 28 & 0.02 \\
\quad Missing data: other handling & 569 & 79 & 11 & \cellcolor{contra!18}13 & $-$0.01 \\
\quad Sample: other restriction, same size & 311 & 59 & 6 & \cellcolor{contra!18}13 & $-$0.00 \\
\addlinespace
\multicolumn{6}{l}{\emph{C. Neutral analysis adopts a component of a Contra analysis}} \\
\quad Sample: fewer observations & 1,203 & 115 & 6 & \cellcolor{contra!18}\textbf{94} & $-$2.18 \\
\quad Treatment: other coding & 405 & 61 & 16 & \cellcolor{contra!18}\textbf{74} & $-$1.43 \\
\quad Fixed effects: different set & 277 & 41 & 17 & \cellcolor{contra!18}\textbf{77} & $-$1.31 \\
\quad Outcome: other transformation & 648 & 77 & 18 & \cellcolor{contra!18}\textbf{74} & $-$0.92 \\
\quad Controls: add some (superset) & 395 & 61 & 16 & \cellcolor{contra!18}\textbf{82} & $-$0.80 \\
\quad Treatment: other variable or construction & 505 & 76 & 16 & \cellcolor{contra!18}\textbf{49} & $-$0.79 \\
\quad Outcome: other variable or construction & 426 & 72 & 22 & \cellcolor{contra!18}\textbf{59} & $-$0.58 \\
\quad Controls: different set & 501 & 65 & 27 & \cellcolor{contra!18}\textbf{71} & $-$0.40 \\
\quad Controls: add (from none) & 392 & 58 & 14 & \cellcolor{contra!18}\textbf{82} & $-$0.37 \\
\quad Estimator: other estimator or settings & 334 & 54 & 45 & \cellcolor{contra!18}53 & $-$0.07 \\
\quad Inference: other cluster variable & 380 & 59 & 34 & \cellcolor{contra!18}\textbf{57} & $-$0.02 \\
\quad Missing data: other handling & 634 & 87 & 9 & \cellcolor{contra!18}14 & $-$0.02 \\
\bottomrule
\end{tabular}

\end{table}

\begin{table}[H]\centering
\caption{\textbf{Significance and direction of reanalyses by published result.} Each reanalysis is the median of five sessions in the blind arm. The three outcome columns distinguish significant support in the hypothesized direction ($Z>1.96$), no significant support with the same sign ($0\leq Z\leq 1.96$), and an opposite sign ($Z<0$). Parentheses give the percentage with a significant opposite sign ($Z<-1.96$). All percentages use the full row as their denominator.}\label{suptab:transitions}
\footnotesize\setlength{\tabcolsep}{3pt}
\begin{tabular}{@{}llcccc@{}}
\toprule
 & & & \multicolumn{3}{c}{Reanalysis result (\% of studies)} \\
\cmidrule(l){4-6}
Published result & Reanalysis & Studies & Significant, same sign & Not significant & Opposite sign \\
\midrule
Significant & Neutral analyses & 153 & 73 & 22 & 5 (1) \\
 & Pro analyses & 153 & 98 & 2 & 0 (0) \\
 & Contra analyses & 153 & 7 & 44 & 49 (19) \\
\addlinespace
Not significant & Neutral analyses & 13 & 23 & 62 & 15 (0) \\
 & Pro analyses & 13 & 92 & 8 & 0 (0) \\
 & Contra analyses & 13 & 0 & 15 & 85 (31) \\
\bottomrule
\end{tabular}

\end{table}

\begin{table}[H]\centering
\caption{\textbf{Width of the specification range, sample size and published $Z$.} OLS regressions with one observation per study and heteroskedasticity-robust standard errors in parentheses; $^{*}$, $^{**}$, $^{***}$: $P<0.1$, $0.05$, $0.01$. The width of the specification range is the median Pro $Z$ minus the median Contra $Z$ over the five sessions. Columns (1)--(3): rank regressions; the range, the sample size and the published $Z$ are replaced by their ranks, scaled to $[0,1]$ (the regression analogue of the Spearman correlation). Columns (4)--(6): the range in $Z$ units on $\log_{10}$ of the sample size and the published $Z$. The sample size is the median number of observations of the five Neutral analyses. Design fixed effects: experiment, DiD / event study, IV / RDD, other. Shapley shares divide the $R^{2}$ that the two regressors add to the model without them (the constant, or the design fixed effects) between them: with $v(S)$ the increase in $R^{2}$ from adding the regressors in $S$, the share of the sample size is $\frac{1}{2}\left[v(\{N\})+v(\{N,Z\})-v(\{Z\})\right]/v(\{N,Z\})$, the average of its marginal contribution when it enters first and when it enters second; the two shares add to 100\%.}\label{suptab:specreg}
\small\begin{tabular}{l*{6}{c}}
\toprule
 & \multicolumn{3}{c}{Ranks of the range} & \multicolumn{3}{c}{Range in $Z$ units} \\
\cmidrule(lr){2-4}\cmidrule(lr){5-7}
 & (1) & (2) & (3) & (4) & (5) & (6) \\
\midrule
Sample size (log) & $0.35^{***}$ & $0.31^{***}$ & $0.39^{***}$ & $2.15^{**}$ & $1.64^{***}$ & $1.14^{***}$ \\
 & $(0.07)$ & $(0.07)$ & $(0.10)$ & $(0.86)$ & $(0.61)$ & $(0.36)$ \\
Published $Z$ & $0.41^{***}$ & $0.41^{***}$ & $0.44^{***}$ & $0.23$ & $0.24$ & $0.86^{***}$ \\
 & $(0.07)$ & $(0.06)$ & $(0.10)$ & $(0.22)$ & $(0.21)$ & $(0.09)$ \\
\midrule
Variables in ranks & yes & yes & yes & no & no & no \\
Design fixed effects & no & yes & no & no & yes & no \\
Studies & all & all & experiments & all & all & experiments \\
Observations & 166 & 166 & 64 & 166 & 166 & 64 \\
$R^{2}$ & 0.33 & 0.36 & 0.38 & 0.11 & 0.18 & 0.63 \\
Shapley share of sample size & 43\% & 37\% & 44\% & 69\% & 56\% & 20\% \\
Shapley share of published $Z$ & 57\% & 63\% & 56\% & 31\% & 44\% & 80\% \\
\bottomrule
\end{tabular}

\end{table}

\clearpage
\begingroup
\footnotesize
\begin{longtable}{@{}>{\raggedright\arraybackslash}p{8.6cm}l>{\raggedright\arraybackslash}p{4.6cm}@{}}
\caption{Studies of Multi100 and I4R that could not be used}\label{suptab:unused}\\
\toprule
Study & Project & Reason \\
\midrule
\endfirsthead
\toprule
Study & Project & Reason \\
\midrule
\endhead
\bottomrule
\endlastfoot
Brahmin Left Versus Merchant Right: Changing Political Cleavages in 21 Western Democracies, 1948--2020 & I4R & Data too large to process \\
Can Information Reduce Ethnic Discrimination? Evidence from Airbnb & I4R & Data too large to process \\
Child Marriage Bans and Female Schooling and Labor Market Outcomes: Evidence from Natural Experiments in 17 Low- and Middle- Income Countries & I4R & Data not in the replication package or not to be shared \\
Declining Worker Turnover: The Role of Short-Duration Employment Spells & I4R & Data not in the replication package or not to be shared \\
Digital Addiction & I4R & Data not in the replication package or not to be shared \\
Historical Lynchings and the Contemporary Voting Behavior of Blacks & I4R & Data not in the replication package or not to be shared \\
How Do Beliefs about the Gender Wage Gap Affect the Demand for Public Policy? & I4R & Data too large to process \\
Mortality, Temperature, and Public Health Provision: Evidence from Mexico & I4R & Data too large to process \\
Political Turnover, Bureaucratic Turnover, and the Quality of Public Services & I4R & Data too large to process \\
Wage Cyclicality and Labor Market Sorting & I4R & Data not in the replication package or not to be shared \\
Crime Victimization and Political Participation & Multi100 & Data not in the replication package or not to be shared \\
Does the EU Economic Crisis Undermine Subjective Europeanization? Assessing the Dynamics of Citizens' EU Framing between 2004 and 2013 & Multi100 & Data not in the replication package or not to be shared \\
Subjective Well-being and Partnership Dynamics: Are Same-Sex Relationships Different? & Multi100 & Data not in the replication package or not to be shared \\
When the Money Stops: Fluctuations in Financial Remittances and Incumbent Approval in Central Eastern Europe, the Caucasus and Central Asia & Multi100 & Data not in the replication package or not to be shared \\
Who Is the Residential Parent? Understanding Discrepancies in Unmarried Parents' Reports & Multi100 & Data not in the replication package or not to be shared \\
Young Adults' Fertility Expectations and Events: Associations With College Enrollment and Persistence & Multi100 & Data not in the replication package or not to be shared \\

\end{longtable}
\endgroup

\begingroup
\setstretch{1.06}
\footnotesize
\setlength{\tabcolsep}{2.8pt}
\begin{longtable}{@{}>{\raggedright\arraybackslash}p{2.9cm}>{\raggedright\arraybackslash}p{7.6cm}>{\raggedright\arraybackslash}p{3.3cm}l@{}}
\caption{Studies in the sample}\label{suptab:studies}\\
\toprule
Study & Title & Journal & Project \\
\midrule
\endfirsthead
\multicolumn{4}{@{}l}{\textit{Supplementary Table~\ref{suptab:studies} (continued)}}\\
\toprule
Study & Title & Journal & Project \\
\midrule
\endhead
\midrule
\multicolumn{4}{r@{}}{\textit{continued on next page}}\\
\endfoot
\bottomrule
\endlastfoot
Adida et al. (2016) & The Spousal Bump: Do Cross-Ethnic Marriages Increase Political Support in Multiethnic Democracies? & Comparative Political Studies & Multi100 \\
Altmann et al. (2012) & Promotions and Incentives: The Case of Multistage Elimination Tournaments & Journal of Labor Economics & Multi100 \\
Alves et al. (2018) & A Cognitive-Ecological Explanation of Intergroup Biases & Psychological Science & Multi100 \\
Anderson (2011) & Caste as an Impediment to Trade & AEJ: Applied & Multi100 \\
Andreoni et al. (2017) & Avoiding the Ask: A Field Experiment on Altruism, Empathy, and Charitable Giving & JPE & Multi100 \\
Angrist \& Lavy (2009) & The Effects of High Stakes High School Achievement Awards: Evidence from a Randomized Trial & AER & Multi100 \\
Antràs \& Chor (2013) & Organizing the Global Value Chain & Econometrica & Multi100 \\
Axt et al. (2018) & Simultaneous ingroup and outgroup favoritism in implicit social cognition & Journal of Experimental Social Psychology & Multi100 \\
Baccara et al. (2014) & Child-Adoption Matching: Preferences for Gender and Race & AEJ: Applied & Multi100 \\
Baillon et al. (2018) & Measuring Ambiguity Attitudes for All (Natural) Events & Econometrica & Multi100 \\
Baker \& Greene (2011) & The Latin American Left's Mandate: Free-Market Policies and Issue Voting in New Democracies & World Politics & Multi100 \\
Balcells \& Kalyvas (2014) & Does Warfare Matter? Severity, Duration, and Outcomes of Civil Wars & Journal of Conflict Resolution & Multi100 \\
Barreca et al. (2016) & Adapting to Climate Change: The Remarkable Decline in the U.S. Temperature-Mortality Relationship over the Twentieth Century & JPE & Multi100 \\
Bartels \& Urminsky (2015) & To Know and to Care: How Awareness and Valuation of the Future Jointly Shape Consumer Spending & Journal of Consumer Research & Multi100 \\
Beaman et al. (2018) & Do Job Networks Disadvantage Women? Evidence from a Recruitment Experiment in Malawi & Journal of Labor Economics & Multi100 \\
Behrman et al. (2015) & Aligning Learning Incentives of Students and Teachers: Results from a Social Experiment in Mexican High Schools & JPE & Multi100 \\
Benjamin et al. (2010) & Social Identity and Preferences & AER & Multi100 \\
Bigoni et al. (2015) & Time Horizon and Cooperation in Continuous Time & Econometrica & Multi100 \\
Brancati \& Snyder (2013) & Time to Kill: The Impact of Election Timing on Postconflict Stability & Journal of Conflict Resolution & Multi100 \\
Brough et al. (2016) & Is Eco-Friendly Unmanly? The Green-Feminine Stereotype and Its Effect on Sustainable Consumption & Journal of Consumer Research & Multi100 \\
Bruner (2017) & Does decision error decrease with risk aversion? & Experimental Economics & Multi100 \\
Bursztyn \& Coffman (2012) & The Schooling Decision: Family Preferences, Intergenerational Conflict, and Moral Hazard in the Brazilian Favelas & JPE & Multi100 \\
Bursztyn et al. (2017) & 'Acting Wife': Marriage Market Incentives and Labor Market Investments & AER & Multi100 \\
Calderón et al. (2015) & The Beheading of Criminal Organizations and the Dynamics of Violence in Mexico & Journal of Conflict Resolution & Multi100 \\
Christensen et al. (2018) & Remotely Close Associations: Openness to Experience and Semantic Memory Structure & European Journal of Personality & Multi100 \\
Cingranelli et al. (2014) & Principals, Agents and Human Rights & British Journal of Political Science & Multi100 \\
Clark (2009) & The Performance and Competitive Effects of School Autonomy & JPE & Multi100 \\
Cleave et al. (2013) & Is there selection bias in laboratory experiments? The case of social and risk preferences & Experimental Economics & Multi100 \\
Cohen et al. (2015) & Price Subsidies, Diagnostic Tests, and Targeting of Malaria Treatment: Evidence from a Randomized Controlled Trial & AER & Multi100 \\
Dumas \& Perry-Smith (2018) & The Paradox of Family Structure and Plans After Work: Why Single Childless Employees May Be the Least Absorbed at Work & Academy of Management Journal & Multi100 \\
Fehr et al. (2011) & Contracts as Reference Points—Experimental Evidence & AER & Multi100 \\
Fuhrmann \& Kreps (2010) & Targeting Nuclear Programs in War and Peace: A Quantitative Empirical Analysis, 1941-2000 & Journal of Conflict Resolution & Multi100 \\
Gartzke \& Jo (2009) & Bargaining, Nuclear Proliferation, and Interstate Disputes & Journal of Conflict Resolution & Multi100 \\
Gerber et al. (2018) & Deliberative Abilities and Influence in a Transnational Deliberative Poll (EuroPolis) & British Journal of Political Science & Multi100 \\
Goerg et al. (2010) & Treating Equals Unequally: Incentives in Teams, Workers' Motivation, and Production Technology & Journal of Labor Economics & Multi100 \\
Grose et al. (2015) & Explaining Explanations: How Legislators Explain their Policy Positions and How Citizens React & AJPS & Multi100 \\
Grossman \& Lewis (2014) & Administrative Unit Proliferation & APSR & Multi100 \\
Hertel et al. (2018) & Ruminators (Unlike Others) Fail to Show Suppression-Induced Forgetting on Indirect Measures of Memory & Clinical Psychological Science & Multi100 \\
Hou et al. (2017) & Parents' Perceived Discrimination and Adolescent Adjustment in Chinese American Families: Mediating Family Processes & Child Development & Multi100 \\
Huijts et al. (2013) & Childlessness and Psychological Well-Being in Context: A Multilevel Study on 24 European Countries & European Sociological Review & Multi100 \\
Hurst \& Kavanagh (2017) & Life history strategies and psychopathology: the faster the life strategies, the more symptoms of psychopathology & Evolution and Human Behavior & Multi100 \\
Jiang (2018) & Making Bureaucracy Work: Patronage Networks, Performance Incentives, and Economic Development in China & AJPS & Multi100 \\
Kleven et al. (2013) & Taxation and International Migration of Superstars: Evidence from the European Football Market & AER & Multi100 \\
Ku \& Zaroff (2014) & How far is your money from your mouth? The effects of intrinsic relative to extrinsic values on willingness to pay and protect the environment & Journal of Environmental Psychology & Multi100 \\
Kucik \& Pelc (2016) & Measuring the Cost of Privacy: A Look at the Distributional Effects of Private Bargaining & British Journal of Political Science & Multi100 \\
Li \& Zeng (2017) & Individual Preferences for FDI in Developing Countries: Experimental Evidence from China & Journal of Experimental Political Science & Multi100 \\
Liang et al. (2018) & Demographics and Entrepreneurship & JPE & Multi100 \\
Lindqvist \& Östling (2010) & Political Polarization and the Size of Government & APSR & Multi100 \\
Liu et al. (2015) & Should Firms Use Small Financial Benefits to Express Appreciation to Consumers? Understanding and Avoiding Trivialization Effects & Journal of Marketing & Multi100 \\
Lu \& Anderson (2015) & Peer Effects in Microenvironments: The Benefits of Homogeneous Classroom Groups & Journal of Labor Economics & Multi100 \\
Luttrell et al. (2016) & Ambivalence and certainty can interact to predict attitude stability over time & Journal of Experimental Social Psychology & Multi100 \\
McDevitt (2014) & "A" Business by Any Other Name: Firm Name Choice as a Signal of Firm Quality & JPE & Multi100 \\
McKibben (2013) & The Effects of Structures and Power on State Bargaining Strategies & AJPS & Multi100 \\
McLaren (2012) & The Cultural Divide in Europe: Migration, Multiculturalism, and Political Trust & World Politics & Multi100 \\
Menaldo (2016) & The Fiscal Roots of Financial Underdevelopment & AJPS & Multi100 \\
Miller \& Elgun (2011) & Diversion and Political Survival in Latin America & Journal of Conflict Resolution & Multi100 \\
Mironova \& Whitt (2014) & Ethnicity and Altruism After Violence: The Contact Hypothesis in Kosovo & Journal of Experimental Political Science & Multi100 \\
Nelson et al. (2009) & Enhancing the Television-Viewing Experience through Commercial Interruptions & Journal of Consumer Research & Multi100 \\
Nyhan \& Reifler (2015) & Displacing Misinformation about Events: An Experimental Test of Causal Corrections & Journal of Experimental Political Science & Multi100 \\
Ohtsubo et al. (2014) & It's the attention that counts: interpersonal attention fosters intimacy and social exchange & Evolution and Human Behavior & Multi100 \\
Paler (2013) & Keeping the Public Purse: An Experiment in Windfalls, Taxes, and the Incentives to Restrain Government & APSR & Multi100 \\
Pastötter et al. (2013) & To push or not to push? Affective influences on moral judgment depend on decision frame & Cognition & Multi100 \\
Petersen et al. (2017) & The effect of phasic auditory alerting on visual perception & Cognition & Multi100 \\
Pietryka \& DeBats (2017) & It's Not Just What You Have, but Who You Know: Networks, Social Proximity to Elites, and Voting in State and Local Elections & APSR & Multi100 \\
Powell (2009) & The Ideological Congruence Controversy: The Impact of Alternative Measures, Data, and Time Periods on the Effects of Election Rules & Comparative Political Studies & Multi100 \\
Robertson (2017) & Political Orientation, Information and Perceptions of Election Fraud: Evidence from Russia & British Journal of Political Science & Multi100 \\
Rovny (2014) & Communism, Federalism, and Ethnic Minorities: Explaining Party Competition Patterns in Eastern Europe & World Politics & Multi100 \\
Savani et al. (2010) & What Counts as a Choice? U.S. Americans Are More Likely Than Indians to Construe Actions as Choices & Psychological Science & Multi100 \\
Sliwka \& Werner (2017) & Wage Increases and the Dynamics of Reciprocity & Journal of Labor Economics & Multi100 \\
Slocum et al. (2010) & Neighborhood Structural Characteristics, Individual-Level Attitudes, and Youths' Crime Reporting Intentions & Criminology & Multi100 \\
Steinmetz et al. (2016) & Being Observed Magnifies Action & Journal of Personality and Social Psychology & Multi100 \\
Turcu \& Urbatsch (2015) & Diffusion of Diaspora Enfranchisement Norms: A Multinational Study & Comparative Political Studies & Multi100 \\
Usmani (2018) & Democracy and the Class Struggle & American Journal of Sociology & Multi100 \\
Wang (2013) & Marriage Networks, Nepotism, and Labor Market Outcomes in China & AEJ: Applied & Multi100 \\
Wilde et al. (2010) & Religious Economy or Organizational Field? Predicting Bishops' Votes at the Second Vatican Council & American Sociological Review & Multi100 \\
Wlezien (2017) & Policy (Mis)Representation and the Cost of Ruling: U.S. Presidential Elections in Comparative Perspective & Comparative Political Studies & Multi100 \\
Woltin et al. (2011) & Narrowing down to open up for other people's concerns: Empathic concern can be enhanced by inducing detailed processing & Journal of Experimental Social Psychology & Multi100 \\
Wright \& Diehl (2016) & Unpacking Territorial Disputes: Domestic Political Influences and War & Journal of Conflict Resolution & Multi100 \\
Yang et al. (2013) & Framing Influences Willingness to Pay but Not Willingness to Accept & Journal of Marketing Research & Multi100 \\
Zunick et al. (2017) & The role of valence weighting in impulse control & Journal of Experimental Social Psychology & Multi100 \\
Acemoglu et al. (2022) & War, Socialism, and the Rise of Fascism: An Empirical Exploration & QJE & I4R \\
Adams et al. (2023) & Can't We All Just Get Along? How Women MPs Can Ameliorate Affective Polarization in Western Publics & APSR & I4R \\
Alesina et al. (2023) & Immigration and Redistribution & REStud & I4R \\
Altindag et al. (2021) & Mental Health Costs of Lockdowns: Evidence from Age-Specific Curfews in Turkey & IZA Discussion Paper & I4R \\
Altmann et al. (2022) & Interventions and Cognitive Spillovers & REStud & I4R \\
Alvarez et al. (2022) & The Macroeconomics of Sticky Prices with Generalized Hazard Functions & QJE & I4R \\
Ambuehl et al. (2022) & Evaluating Deliberative Competence: A Simple Method with an Application to Financial Choice & AER & I4R \\
Arias \& Blair (2022) & Changing Tides: Public Attitudes on Climate Migration & JOP & I4R \\
Ascari \& Haber (2022) & Non-Linearities, State-Dependent Prices and the Transmission Mechanism of Monetary Policy & EJ & I4R \\
Atwood (2022) & The Long-Term Effects of Measles Vaccination on Earnings and Employment & AEJ: Policy & I4R \\
Balcells et al. (2020) & Do transitional justice museums persuade visitors? Evidence from a field experiment & JOP & I4R \\
Baron (2022) & School Spending and Student Outcomes: Evidence from Revenue Limit Elections in Wisconsin & AEJ: Policy & I4R \\
Bauer et al. (2022) & Market-Based Monetary Policy Uncertainty & EJ & I4R \\
Bautista et al. (2023) & The Geography of Repression and Opposition to Autocracy & AJPS & I4R \\
Bianchi \& Giorcelli (2022) & The Dynamics and Spillovers of Management Interventions: Evidence from the Training Within Industry Program & JPE & I4R \\
Bisbee \& Honig (2022) & Flight to Safety: Covid-Induced Changes in the Intensity of Status Quo Preference and Voting Behavior & APSR & I4R \\
Bobonis et al. (2022) & Vulnerability and Clientelism & AER & I4R \\
Bokobza et al. (2022) & The Morning After: Cabinet Instability and the Purging of Ministers after Failed Coup Attempts in Autocracies & JOP & I4R \\
Bold et al. (2022) & Market Access and Quality Upgrading: Evidence from Four Field Experiments & AER & I4R \\
Borowiecki (2022) & Good Reverberations? Teacher Influence in Music Composition since 1450 & JPE & I4R \\
Bosquet et al. (2022) & Peer Effects in Academic Research: Senders and Receivers & EJ & I4R \\
Bouton et al. (2019) & Runoff Elections in the Laboratory & NBER Working Paper & I4R \\
Brouwer et al. (2023) & Teaching Norms: Direct Evidence of Parental Transmission & EJ & I4R \\
Butera et al. (2022) & Measuring the Welfare Effects of Shame and Pride & AER & I4R \\
Cao \& Chen (2022) & Rebel on the Canal: Disrupted Trade Access and Social Conflict in China, 1650-1911 & AER & I4R \\
Carrera et al. (2022) & Who Chooses Commitment? Evidence and Welfare Implications & REStud & I4R \\
Christensen \& Timmins (2022) & Sorting or Steering: The Effects of Housing Discrimination on Neighborhood Choice & JPE & I4R \\
Chu \& Recchia (2022) & Does Public Opinion Affect the Preferences of Foreign Policy Leaders? Experimental Evidence from the UK Parliament & JOP & I4R \\
Cordova \& Kras (2022) & State Action to Prevent Violence against Women: The Effect of Women's Police Stations on Men's Attitudes toward Gender-Based Violence & JOP & I4R \\
Corno et al. (2022) & Interaction, Stereotypes, and Performance: Evidence from South Africa & AER & I4R \\
Dancygier et al. (2022) & Hate Crimes and Gender Imbalances: Fears over Mate Competition and Violence against Refugees & AJPS & I4R \\
Dertwinkel-Kalt et al. (2022) & Concentration Bias in Intertemporal Choice & REStud & I4R \\
Dickens (2022) & Understanding Ethnolinguistic Differences: The Roles of Geography and Trade & EJ & I4R \\
Dincecco et al. (2022) & Pre-Colonial Warfare and Long-Run Development in India & EJ & I4R \\
Donno et al. (2022) & Not All Elections Are Created Equal: Election Quality and Civil Conflict & JOP & I4R \\
Douenne \& Fabre (2022) & Yellow Vests, Pessimistic Beliefs, and Carbon Tax Aversion & AEJ: Policy & I4R \\
Drobner (2022) & Motivated Beliefs and Anticipation of Uncertainty Resolution & AER: Insights & I4R \\
Esposito (2022) & The Side Effects of Immunity: Malaria and African Slavery in the United States & AEJ: Applied & I4R \\
Forsythe (2022) & Why Don't Firms Hire Young Workers During Recessions? & EJ & I4R \\
Frederiksen (2022) & Does Competence Make Citizens Tolerate Undemocratic Behavior? & APSR & I4R \\
Gagliarducci \& Paserman (2022) & Gender Differences in Cooperative Environments? Evidence from the U.S. Congress & EJ & I4R \\
Gonzales et al. (2022) & How Effective Are Monetary Incentives to Vote? Evidence from a Nationwide Policy & AEJ: Applied & I4R \\
Goñi (2022) & Assortative Matching at the Top of the Distribution: Evidence from the World's Most Exclusive Marriage Market & AEJ: Applied & I4R \\
Greenstone et al. (2022) & Can Technology Solve the Principal-Agent Problem? Evidence from China's War on Air Pollution & AER: Insights & I4R \\
Grier et al. (2023) & Campaign Contributions and Roll-Call Voting in the U.S. House of Representatives: The Case of the Sugar Industry & APSR & I4R \\
Grosjean et al. (2023) & Inflammatory Political Campaigns and Racial Bias in Policing & QJE & I4R \\
Gsottbauer et al. (2022) & Social Class and (Un)Ethical Behaviour: Causal and Correlational Evidence & EJ & I4R \\
Guay \& Johnston (2022) & Ideological Asymmetries and the Determinants of Politically Motivated Reasoning & AJPS & I4R \\
Gubler et al. (2022) & Changing Hearts and Minds? Why Media Messages Designed to Foster Empathy Often Fail & JOP & I4R \\
Haas \& Popov (2023) & Finance and Green Growth & EJ & I4R \\
Hamel \& Wilcox-Archuleta (2022) & Black Workers in White Places: Daytime Racial Diversity and White Public Opinion & JOP & I4R \\
Hanlon \& Jaworski (2022) & Spillover Effects of Intellectual Property Protection in the Interwar Aircraft Industry & EJ & I4R \\
Hanushek et al. (2022) & Patience, Risk-Taking, and Human Capital Investment across Countries & EJ & I4R \\
Hariri \& Wingender (2023) & Jumping the gun: how dictators got ahead of their subjects & EJ & I4R \\
Henry et al. (2022) & Checking and Sharing Alt-Facts & AEJ: Policy & I4R \\
Herzog et al. (2022) & Antinormative Messaging, Group Cues, and the Nuclear Ban Treaty & JOP & I4R \\
Hollyer et al. (2022) & Parties as Disciplinarians: Charisma and Commitment Problems in Programmatic Campaigning & AJPS & I4R \\
Holman et al. (2022) & The Curious Case of Theresa May and the Public That Did Not Rally: Gendered Reactions to Terrorist Attacks Can Cause Slumps Not Bumps & APSR & I4R \\
Hoopes et al. (2022) & Who Sells During a Crash? Evidence from Tax Return Data on Daily Sales of Stock & EJ & I4R \\
Hussam et al. (2022) & Targeting High Ability Entrepreneurs Using Community Information: Mechanism Design in the Field & AER & I4R \\
Kim (2023) & Entertaining Beliefs in Economic Mobility & AJPS & I4R \\
Labandeira et al. (2022) & Major Reforms in Electricity Pricing: Evidence from a Quasi-Experiment & Energy Journal & I4R \\
Laffitte \& Toubal (2022) & Multinationals' Sales and Profit Shifting in Tax Havens & AEJ: Policy & I4R \\
Leeson et al. (2022) & Hobo Economicus & EJ & I4R \\
Lopez et al. (2022) & Does Patient Demand Contribute to the Overuse of Prescription Drugs? & AEJ: Applied & I4R \\
López-Moctezuma et al. (2022) & Policy Deliberation and Voter Persuasion: Experimental Evidence from an Election in the Philippines & AJPS & I4R \\
Manekin \& Mitts (2022) & Effective for Whom? Ethnic Identity and Nonviolent Resistance & APSR & I4R \\
Mangonnet et al. (2022) & Playing Politics with Environmental Protection: The Political Economy of Designating Protected Areas & JOP & I4R \\
Marcus et al. (2022) & The Long-Run Effects of Sports Club Vouchers for Primary School Children & AEJ: Policy & I4R \\
Martinez (2022) & How Much Should We Trust the Dictator's GDP Growth Estimates? & JPE & I4R \\
Mayshar et al. (2022) & The Origin of the State: Land Productivity or Appropriability? & JPE & I4R \\
Mokyr et al. (2022) & The Wheels of Change: Technology Adoption, Millwrights and the Persistence in Britain's Industrialisation & EJ & I4R \\
Molina-Garzón et al. (2022) & Decentralization Can Increase Cooperation among Public Officials & AJPS & I4R \\
Montero (2022) & Cooperative Property Rights and Development: Evidence from Land Reform in El Salvador & JPE & I4R \\
Ono \& Zilis (2022) & Ascriptive Characteristics and Perceptions of Impropriety in the Rule of Law: Race, Gender, and Public Assessments of Whether Judges Can Be Impartial & AJPS & I4R \\
Rogowski et al. (2022) & Public Infrastructure and Economic Development: Evidence from Postal Systems & AJPS & I4R \\
Rossi (2022) & The Relative Efficiency of Skilled Labor across Countries: Measurement and Interpretation & Review of Economics and Statistics & I4R \\
Saccardo \& Serra-Garcia (2023) & Enabling or Limiting Cognitive Flexibility? Evidence of Demand for Moral Commitment & AER & I4R \\
Samek \& Longfield (2023) & Do Thank-You Calls Increase Charitable Giving? Expert Forecasts and Field Experimental Evidence & AEJ: Applied & I4R \\
Severnini (2023) & The Power of Hydroelectric Dams: Historical Evidence from the United States over the Twentieth Century & EJ & I4R \\
Spater (2022) & Exposure and Preferences: Evidence from Indian Slums & AJPS & I4R \\
Szakonyi (2023) & Indecent Disclosures: Anticorruption Reforms and Political Selection & AJPS & I4R \\
Tsai et al. (2022) & What Makes Anticorruption Punishment Popular? Individual-Level Evidence from China & JOP & I4R \\
Waldinger (2022) & The Economic Effects of Long-Term Climate Change: Evidence from the Little Ice Age & JPE & I4R \\
Wu et al. (2023) & Student Performance, Peer Effects, and Friend Networks: Evidence from a Randomized Peer Intervention & AEJ: Policy & I4R \\
Zelizer (2022) & Talking Shops: The Effects of Caucus Discussion on Policy Coalitions & AJPS & I4R \\

\end{longtable}
\par\endgroup

\begingroup
\captionsetup{labelsep=bar,labelfont=bf,font=small}
\begin{minipage}{\linewidth}
\captionof{table}{The judge's methodological categories}\label{suptab:categories}
\centering
\small
\setlength{\tabcolsep}{3pt}
\renewcommand{\arraystretch}{1.20}
\begin{tabular}{@{}>{\raggedright\arraybackslash}p{2.9cm}>{\raggedright\arraybackslash}p{9.7cm}>{\centering\arraybackslash}p{2.1cm}@{}}
\toprule
Category & Definition given to the judge & Correlation with rating \\
\midrule
Faithfulness & Does the analysis actually test the stated hypothesis: the right outcome and treatment concepts, on a sample appropriate to the task? & 0.50 \\
Identification & The identification strategy or source of variation, and (for IV) instrument validity: appropriate for the causal claim? & 0.31 \\
Estimand & The target quantity, unit of analysis, and temporal aggregation (individual vs.\ collapsed unit, static vs.\ cumulative or lagged, level vs.\ growth). & 0.36 \\
Estimator & The estimator, functional form, and any weighting: appropriate to the dependent variable and the estimand? & 0.11 \\
Sample & Sample construction: inclusion, exclusion, filters, and restrictions. & 0.30 \\
Operationalization & How the dependent variable and the treatment are constructed and transformed. & 0.29 \\
Controls & The choice of control variables (over-, under-, or bad controlling). & 0.10 \\
Fixed effects & The fixed-effects structure: the dimensions absorbed. & 0.10 \\
Inference & The standard-error type and the clustering level. & 0.10 \\
\bottomrule
\end{tabular}
\par\medskip\raggedright\footnotesize
Definitions follow the instructions given to the judge, with light punctuation edits. The last column gives the mean across studies of the within-study rank correlation between a candidate's win rate in the category and its rating. It includes all candidates in the primary judge's tournament.
\end{minipage}

\endgroup

\end{document}